\pdfoutput=1
\documentclass[a4paper,11pt]{article}

\usepackage[T1]{fontenc}
\usepackage[utf8]{inputenc}
\usepackage{lmodern}
\usepackage{amsmath,amssymb,amsthm}
\usepackage{booktabs}
\usepackage{graphicx}
\usepackage{placeins}
\usepackage[margin=2.5cm]{geometry}
\usepackage[expansion=false]{microtype}
\usepackage{tikz}
\usepackage[colorlinks=true,linkcolor=blue!50!black,citecolor=blue!50!black,urlcolor=blue!50!black]{hyperref}
\newtheorem{theorem}{Theorem}[section]
\newtheorem{lemma}[theorem]{Lemma}
\newtheorem{proposition}[theorem]{Proposition}
\newtheorem{corollary}[theorem]{Corollary}
\newtheorem{conjecture}[theorem]{Conjecture}
\theoremstyle{definition}

\theoremstyle{remark}
\newtheorem{remark}[theorem]{Remark}

\newcommand{\C}{\mathbb{C}}
\newcommand{\R}{\mathbb{R}}
\newcommand{\Z}{\mathbb{Z}}
\newcommand{\iu}{\mathrm{i}}
\newcommand{\ket}[1]{\lvert #1\rangle}
\newcommand{\bra}[1]{\langle #1\rvert}
\newcommand{\braket}[2]{\langle #1\vert #2\rangle}
\newcommand{\hb}{h_2}
\newcommand{\gb}{g}
\newcommand{\Hs}{\mathrm{H}}
\newcommand{\Ent}{\mathcal E}
\newcommand{\sX}{\mathsf X}
\newcommand{\sY}{\mathsf Y}
\newcommand{\sZ}{\mathsf Z}
\newcommand{\dpi}[1]{|#1|_\pi}

\title{Entropic uncertainty for three, four and five bases\\ of the Brierley--Weigert--Bengtsson family in dimension four}
\author{Stefano Scacchetti\\ \small University of Pavia}
\date{November 2026}

\begin{document}
\maketitle

\begin{abstract}
Brierley, Weigert and Bengtsson showed that every set of mutually unbiased bases (MUBs) in $\C^4$ is equivalent to a subset of a triple $\{I,F_4(x),H_4(y,z)\}$ or of a complete set $\{I,F_4,H_4,J_4,K_4\}$, where $F_4(x),H_4(y,z),J_4(r,s),K_4(t,u)$ depend on seven angles $\theta=(x,y,z,r,s,t,u)$, all equal to $\frac\pi2$ for the complete set. We let the seven angles vary independently and study the minimum $q_T(\theta)$ over pure states of the sum of the Shannon entropies in the bases of a subset $T$ (writing $I,F,H,J,K$ for the bases given by the columns of the five matrices, $q_{IFH}$ is the minimum for $T=\{I,F,H\}$ and $q$ the minimum for all five bases).
There is a fixed real orthonormal basis, drawn as the vertices of a tetrahedron, such that the two columns of $H_4$, $J_4$ or $K_4$ in the plane of an edge are obtained from the two vertices of that edge by a rotation fixed by the angle of the edge. Where we determine the minimising states, they are, with one exception, vertices of this tetrahedron or midpoints of its edges.
For three bases we show that $q_{IFH}=3$ for every $\theta$, classify the minimisers, and give sharp bounds with equality conditions for the triples containing exactly two of $H_4,J_4,K_4$.
For four bases we give lower bounds that are attained on explicit sets of parameters; for $\{I,F,J,K\}$ the bound valid for every $\theta$ is only $3$.
For five bases we prove $4\le q\le7$, show that $q=4$ exactly on four tori, and prove $q=5$ on explicit families and $q=6$ at explicit points; at the $64$ points where $x=\frac\pi2$ and the other six angles lie in $\frac\pi2\Z$, these results prove cases of the conjecture that $q$ equals the smallest entropy sum at a vertex.
\end{abstract}

\tableofcontents

\section{Introduction}\label{sec:setting}

\paragraph{From Heisenberg to entropic uncertainty relations.}
The uncertainty principle is usually first met in the Heisenberg--Robertson form: for two observables $A,B$ and a state $\psi$,
\begin{equation}\label{eq:robertson}
 \Delta A\,\Delta B\ \ge\ \tfrac12\,\bigl|\langle\psi|[A,B]|\psi\rangle\bigr|,\qquad (\Delta A)^2=\langle\psi|A^2|\psi\rangle-\langle\psi|A|\psi\rangle^2 .
\end{equation}
For finite-dimensional systems this statement has two defects.
(i) The right-hand side depends on the state. If $\psi$ is an eigenvector of $A$ or of $B$, then $\langle\psi|[A,B]|\psi\rangle=0$ and \eqref{eq:robertson} is trivial, so it does not give a bound that holds for all states.
(ii) The variances depend on the numerical values attached to the outcomes: replacing the eigenvalues of $A$ by other numbers, without changing the measurement, changes $\Delta A$ and the bound, although the measurement and its outcome probabilities are the same. One would like a measure of uncertainty that depends only on the probabilities of the outcomes.
Entropic uncertainty relations have both properties. The Shannon entropy $\Hs(p)=-\sum_kp_k\log p_k$ of the outcome probabilities $p=(p_k)$ (all logarithms are in base $2$) does not see the labels of the outcomes, and the sum of the entropies of two measurements has a lower bound that does not depend on the state \cite{MU88} (see \cite{WW10,CBTW17} for surveys). The relevant question is then how large this state-independent bound can be, and it is largest for measurements that are as ``incompatible'' as possible.

\paragraph{Example: a qubit.} In $\C^2$ the eigenbases of the Pauli matrices $\sigma_z,\sigma_x,\sigma_y$ are pairwise unbiased: for instance $|\braket{0}{\pm}|^2=\frac12$ with $\ket\pm=(\ket0\pm\ket1)/\sqrt2$.
For $\psi=\ket0$ we have $\Delta\sigma_z=0$ and $\langle\psi|[\sigma_z,\sigma_x]|\psi\rangle=2\iu\langle\psi|\sigma_y|\psi\rangle=0$, so \eqref{eq:robertson} reads $0\ge0$ and gives no information.
The entropies of the outcome probabilities are $\Hs(1,0)=0$ for $\sigma_z$ and $\Hs(\frac12,\frac12)=1$ for $\sigma_x$, and their sum is $1>0$; this is the Maassen--Uffink value $-2\log\frac1{\sqrt2}=1$, which holds for every state.

\paragraph{Mutually unbiased bases.}
Two orthonormal bases $\{\ket{a_j}\}$ and $\{\ket{b_k}\}$ of $\C^d$ are \emph{mutually unbiased} if
\begin{equation}\label{eq:mub}
 |\braket{a_j}{b_k}|^2=\frac1d\qquad\text{for all }j,k .
\end{equation}
Physically, this is maximal complementarity: if the state is one of the vectors $\ket{a_j}$, so that the outcome of the first measurement is certain, then the outcomes of the second measurement are uniformly distributed, and vice versa. A set of pairwise unbiased bases (MUBs) is the natural family of measurements for which one expects the strongest uncertainty relations.
MUBs are also useful in practice: a complete set of $d+1$ MUBs gives an optimal scheme for quantum state tomography, and sets of MUBs underlie quantum key distribution protocols, locking of classical information and several foundational arguments \cite{DEBZ10,WW10,CBTW17,BW07}.

\paragraph{The problem of this paper.}
Dimension four is the first case in which MUBs have a rich structure: pairs and triples of MUBs in $\C^4$ come in continuous families, while the complete set of five MUBs is unique \cite{BSTW07,BWB10}. All sets of MUBs in $\C^4$ were classified by Brierley, Weigert and Bengtsson \cite{BWB10}: they come from five explicit unitary matrices $I,F_4(x),H_4(y,z),J_4(r,s),K_4(t,u)$ that depend on seven angles $\theta=(x,y,z,r,s,t,u)$ (given explicitly in \S\ref{sec:background}), and the angles are all $\frac\pi2$ at the complete set of five MUBs, the point $\theta_{\mathrm{MUB}}$. We write $I,F,H,J,K$ for the five orthonormal bases formed by the columns of these matrices. Entropic uncertainty relations for MUBs \cite{MU88,Iva92,SR93,SR95,Aza04,BW07,WYM09,WW10,CBTW17} are usually stated at a fixed set of bases. We ask how the optimal bound depends on the bases when the seven angles take arbitrary values, so that the bases move away from $\theta_{\mathrm{MUB}}$ and in general stop being unbiased. For each choice of $\theta$ and each set $T$ of three, four or five of the bases, let $h_B(\psi)=-\sum_kp_k\log p_k$, with $p_k=|\braket{b_k}{\psi}|^2$, be the Shannon entropy of the outcome of the measurement of a unit vector $\psi\in\C^4$ in the basis $B=\{\ket{b_k}\}$. We ask for the optimal lower bound $q_T(\theta)$ of the entropic sum of the bases of $T$,
\begin{equation}\label{eq:SigmaT}
 \Sigma_T(\psi):=\sum_{B\in T}h_B(\psi),\qquad q_T(\theta):=\min_{\|\psi\|=1}\Sigma_T(\psi),
\end{equation}
and study how it changes with $\theta$. We write $q_{IFH}$ and $\Sigma_{IFH}$ for $T=\{I,F,H\}$, and similarly for the other sets, and $q$ and $\Sigma$ for the five bases (the entropies $h_B(\rho)$ of mixed states are defined in \S\ref{sec:known}).
The key to the analysis is a fixed real orthonormal basis of $\C^4$, which we draw as the four vertices of a tetrahedron. Each column of $H_4$, $J_4$ or $K_4$ is obtained from two of these vertices by a rotation whose angle is one of the seven parameters, and the six edges of the tetrahedron carry the angles $y,z,r,s,t,u$ (\S\ref{sec:vertex}); an edge is \emph{closed} if its angle lies in $\pi\Z$ and \emph{balanced} if it lies in $\frac\pi2+\pi\Z$. The vertices themselves, and the points halfway along the edges, are explicit states whose entropies are easy to compute; they give the upper bounds for $q_T$, and in all cases where we can determine the minimum, with one exception (Theorem~\ref{thm:edge3}(ii)), these are the states that realise it. Lower bounds come from splitting the bases into pairs of unbiased bases.

\paragraph{Overview of the results.}
For three bases the angles can vary while the bases stay inside the MUBs: $I,F,H$ are pairwise unbiased for every $\theta$, and every triple of MUBs in $\C^4$ is equivalent to one of these triples \cite{BWB10}. Theorem~\ref{thm:IFH} therefore gives $q_T=3$ and the minimising states for every triple of MUBs in $\C^4$, whereas in dimension five inequivalent triples of MUBs have different bounds \cite{SCBMMS25}. Triples containing two of $H,J,K$ can drop to $2$, and $H,J,K$ together to $0$ (\S\ref{sec:three}).
For four bases we give lower bounds that are attained on explicit sets of parameters (\S\ref{sec:four}); for $\{I,F,J,K\}$ the bound valid for every $\theta$ is only $3$, and $q_{IFJK}\ge4$ is a conjecture supported by numerics (\S\ref{sec:numerics}).
For the complete set of five MUBs in $\C^4$ the optimal bound is $7$, but to our knowledge this value is known only from numerics \cite{RMM17}; the best analytic lower bound we know of is $2+3\log3\approx6.75$ \cite{SR95}.
As soon as the angles leave $\theta_{\mathrm{MUB}}$ (modulo $\pi$), the five bases are no longer pairwise unbiased: $H,J,K$ are pairwise unbiased only if all six angles $y,z,r,s,t,u$ lie in $\frac\pi2+\pi\Z$ (by Lemma~\ref{lem:edge}(1)), and $F$ is unbiased with $J$ or $K$ only under the conditions of Lemma~\ref{lem:mu}.
Away from $\theta_{\mathrm{MUB}}$ neither the collision bound nor the values of \cite{RMM17} apply, and the Maassen--Uffink bound on two disjoint pairs gives only $4$.
For the minimum $q$ of the sum of the five entropies we prove that $4\le q\le7$ for every $\theta$ and that $q=4$ exactly on four tori (Theorem~\ref{thm:five4}), and that $q$ takes the values $5$ and $6$ on explicit sets of parameters (Theorems~\ref{thm:five5}, \ref{thm:tri}, \ref{thm:cycle}).
At $\theta_{\mathrm{MUB}}$ the bound $q\ge5$ of Theorem~\ref{thm:five5} is weaker than $6.75$, but it holds on a region of parameters where the bases are not all unbiased, and it is an equality on three-parameter families inside that region.
For five bases the best vertex gives $q\le7-\Delta$ at the $64$ points where $x=\frac\pi2$ and $y,z,r,s,t,u\in\frac\pi2\Z$, with $\Delta$ the largest number of closed edges at one vertex. We conjecture that this is an equality (Conjecture~\ref{conj:skel}); for $\Delta=0$ it is $q(\theta_{\mathrm{MUB}})=7$, and \S\ref{sec:five} proves it for $\Delta=3$, $\Delta=2$ and part of $\Delta=1$.
Most lower bounds come from splitting the set of bases into disjoint pairs of unbiased bases and applying the Maassen--Uffink bound to each pair; where this is not enough we use the collision bound (for $I,F,H$), a two-qubit decomposition with the Holevo bound (\S\ref{sec:frame}), or the bound of Berta et al.\ for real bases (\S\ref{sec:five-skel}).

\paragraph{Contributions.} We use the bases of \cite{BWB10}, the inequalities of \S\ref{sec:known} and, at $\theta_{\mathrm{MUB}}$, the numerical values of \cite{RMM17}. To our knowledge the following are new:
\begin{itemize}
\item for independent angles, the description of $H,J,K$ as rotations on the edges of a tetrahedron in a fixed real basis (Lemma~\ref{lem:edge}), and the symmetries that follow from it;
\item for three bases, the minimisers of $\Sigma_{IFH}$ for every $\theta$ (the value $3$ is the collision bound), and the value $2$ with its minimisers for the triples containing two of $H,J,K$, including case (ii) of Theorem~\ref{thm:edge3} for $FJK$;
\item for four bases, sufficient conditions for $q_{IFHJ}=q_{IFHK}=4$ and $q_{IFJK}=4$, and $q_{IHJK}\ge3$ when both edges of one of $H,J,K$ are balanced;
\item for five bases, $q=4$ exactly on four tori, the upper bound $q\le U^\ast\le7$, where $U^\ast$ is the smallest value of $\Sigma$ at a vertex, and the stability estimate (Theorems~\ref{thm:five4}, \ref{thm:stab}), and the exact values $5$ and $6$ off $\theta_{\mathrm{MUB}}$ (Theorems~\ref{thm:five5}, \ref{thm:tri}, \ref{thm:cycle}), which together with Theorem~\ref{thm:five4} prove $57$ of the $64$ cases of Conjecture~\ref{conj:skel}.
\end{itemize}

\S\ref{sec:tools} collects the background (measurements, MUBs, the five bases, the entropies and the known inequalities) and the main tool, the vertex basis. \S\ref{sec:three} treats three bases: $I,F,H$ stay unbiased and $q_{IFH}=3$ everywhere, while a triple with two of $H,J,K$ can drop to $2$, the value at a suitable vertex.
The triples bound the quadruples containing $H,J,K$ (\S\ref{sec:four}), and a bound on three entropies proved with a two-qubit frame (\S\ref{sec:frame}) is the core of the bound $q\ge5$ for five bases (\S\ref{sec:five}). \S\ref{sec:numerics} presents the numerical results, with two figures (the $x$-line of Conjecture~\ref{conj:xline} and the quadruple $IFJK$ of Conjecture~\ref{conj:IFJK}), and \S\ref{sec:nummethods} the numerical methods behind them. \S\ref{sec:progression} tabulates the results and lists what is open.

\paragraph{Numerics.} All numerical minima quoted in the paper, except the values of \cite{RMM17}, are upper bounds on minima computed by the procedure of \S\ref{sec:nummethods}; the numerical results are in \S\ref{sec:numerics}.

\section{Background and tools}\label{sec:tools}

\subsection{Measurements, MUBs and the five bases}\label{sec:background}

\paragraph{Measurements and pure states.} A state of a four-level system is a density matrix $\rho$ on $\C^4$; it is pure if $\rho=\ket\psi\!\bra\psi$ with $\|\psi\|=1$.
A projective measurement in an orthonormal basis $B=\{\ket{b_k}\}_{k=0}^3$ of $\C^4$ (the columns of a unitary matrix) gives the outcome $k$ with the probability given by the Born rule
\begin{equation}\label{eq:born}
 p^B_k(\rho)=\langle b_k|\rho|b_k\rangle .
\end{equation}
For a unit vector $\psi$ we write $p^B(\psi)$ for $\rho=\ket\psi\!\bra\psi$. Only these probabilities enter the entropies below; the phases and the order of the vectors of a basis play no role.
Here $h_B(\rho)$ and $\Sigma_T(\rho)=\sum_{B\in T}h_B(\rho)$ are the entropy of the measurement in $B$, defined in \eqref{eq:hB}, and the entropic sum \eqref{eq:SigmaT} over a set $T$ of bases, for a density matrix $\rho$.

\paragraph{Reduction to pure states.} Let $\rho=\sum_i\lambda_i\ket{\psi_i}\!\bra{\psi_i}$ be a spectral decomposition. Since $p^B(\rho)=\sum_i\lambda_ip^B(\psi_i)$ is linear in $\rho$ and the Shannon entropy is concave, $h_B(\rho)\ge\sum_i\lambda_ih_B(\psi_i)$ for every $B$, and summing over $B\in T$
\begin{equation}\label{eq:purereduction}
 \Sigma_T(\rho)\ \ge\ \sum_i\lambda_i\,\Sigma_T(\psi_i)\ \ge\ \min_{\|\psi\|=1}\Sigma_T(\psi).
\end{equation}
Hence the minimum of $\Sigma_T$ over all states equals its minimum over pure states, and all statements below concern pure states. The unit sphere is compact and $\Sigma_T$ continuous, so the minimum is attained.
Mixed states will nevertheless reappear as an auxiliary device, in the proofs of \S\ref{sec:frame} and \S\ref{sec:five-skel} (see the remark after Corollary~\ref{cor:berta}).

\paragraph{MUBs in $\C^d$ and the case $d=4$.} A set of pairwise unbiased bases \eqref{eq:mub} of $\C^d$ has at most $d+1$ elements. This maximum is attained when $d$ is a prime or a power of a prime, by explicit constructions; $d=4=2^2$ is such a case, and the complete set consists of five bases.
When $d$ is not a prime power, it is not known whether $d+1$ MUBs exist: already for $d=6$ no set of more than three MUBs is known, and the existence of a complete set is one of the best known open problems on MUBs \cite{DEBZ10}.
In $\C^4$ all sets of MUBs have been classified \cite{BWB10}. The complete set of five MUBs is unique up to equivalence, but smaller sets are not: the Hadamard matrices of order four form the one-parameter family $F_4(x)$ (given below), so pairs of MUBs come in a continuous family, and triples in a family of the form $\{I,F_4(x),H_4(y,z)\}$ \cite{BSTW07,BWB10}. Dimension four is the smallest dimension in which pairs and triples of MUBs form continuous families of inequivalent sets; in dimensions two and three every set of MUBs is unique up to equivalence.
Here, sets of bases are \emph{equivalent} if they are related by a unitary, by rephasing and permuting the vectors of each basis, and by complex conjugation.
The family of \cite{BWB10} consists of the five bases below, which depend on seven angles and are the object of this paper. The vertex basis of \S\ref{sec:vertex} is a real basis, unbiased with $I$ and $F$, in which they take a simple form.

\paragraph{The five bases of Brierley, Weigert and Bengtsson \cite{BWB10}.} With $E_\alpha=e^{\iu\alpha}$ and $\theta=(x,y,z,r,s,t,u)\in\R^7$, $I=\mathbf 1_4$ and
\[
\begin{aligned}
 F_4(x)&=\tfrac12\begin{pmatrix}1&1&1&1\\ 1&1&-1&-1\\ 1&-1&\iu E_x&-\iu E_x\\ 1&-1&-\iu E_x&\iu E_x\end{pmatrix}, &
 H_4(y,z)&=\tfrac12\begin{pmatrix}1&1&1&1\\ 1&1&-1&-1\\ -E_y&E_y&E_z&-E_z\\ E_y&-E_y&E_z&-E_z\end{pmatrix},\\
 J_4(r,s)&=\tfrac12\begin{pmatrix}1&1&1&1\\ E_r&-E_r&E_s&-E_s\\ -1&-1&1&1\\ E_r&-E_r&-E_s&E_s\end{pmatrix}, &
 K_4(t,u)&=\tfrac12\begin{pmatrix}1&1&1&1\\ E_t&-E_t&E_u&-E_u\\ E_t&-E_t&-E_u&E_u\\ -1&-1&1&1\end{pmatrix}.
\end{aligned}
\]
As in \S\ref{sec:setting}, $I,F,H,J,K$ also denote the bases formed by the columns $e_k$, $f_k$, \dots. Brierley, Weigert and Bengtsson introduce $J_4,K_4$ only at $x=\frac\pi2$, as the bases unbiased with $I$ and $F_4(\frac\pi2)$.
We let all seven angles vary independently; for $x\neq\frac\pi2$, $J_4$ and $K_4$ are in general no longer unbiased with $F_4(x)$.

\paragraph{Symmetries.} Adding $\pi$ to an angle permutes the columns of one matrix, so every $q_T$ is $\pi$-periodic in each angle.
Exchanging the coordinates $e_2,e_3$ fixes the bases $I,F(x),H(y,z)$ and maps $J(r,s)$ to $K(r,s)$; hence $q_T$ is invariant under $J\leftrightarrow K$, $(r,s)\leftrightarrow(t,u)$. Complex conjugation maps the family at $\theta$ to the family at $-\theta$ (up to column permutations), so $q_T(\theta)=q_T(-\theta)$. Further symmetries come from permuting the vertex basis of \S\ref{sec:vertex}; at $x\in\frac\pi2+\pi\Z$ they act on $y,z,r,s,t,u$ as the $24$ symmetries of a tetrahedron.

\paragraph{Known values at the MUB point.} For $L$ MUBs in $\C^4$ the tight bounds are $2,3,5,7$ for $L=2,3,4,5$; the values for $L=4,5$ were obtained numerically by Riccardi, Macchiavello and Maccone \cite{RMM17}.
Averaging Lemma~\ref{lem:MU} over all pairs gives $L$; Ballester and Wehner showed that this bound is attained by suitable sets of up to three MUBs in $\C^4$ \cite{BW07}. The collision bound (Lemma~\ref{lem:coll}) gives $3$, $4\log\frac{16}7\approx4.77$, $5\log\frac52\approx6.61$ for $L=3,4,5$; so the value $3$ for $L=3$ is analytic.

\subsection{Entropies and known inequalities}\label{sec:known}

\paragraph{Dictionary of entropies.} Logarithms are in base $2$. For a probability vector $p=(p_k)$ the Shannon entropy is
\begin{equation}\label{eq:shannon}
 \Hs(p)=-\sum_kp_k\log p_k ,
\end{equation}
and for a random variable it is the entropy of its law. For a basis $B$ and a density matrix $\rho$, the entropy of the measurement in $B$ is the Shannon entropy \eqref{eq:shannon} of the Born probabilities \eqref{eq:born},
\begin{equation}\label{eq:hB}
 h_B(\rho)=\Hs\bigl(p^B(\rho)\bigr);\qquad h_B(\psi)=h_B(\ket\psi\!\bra\psi)\ \text{for a unit vector }\psi .
\end{equation}
The binary entropy, used to define the edge function below, is
\begin{equation}\label{eq:h2}
 \hb(p)=-p\log p-(1-p)\log(1-p),\qquad 0\le p\le1 .
\end{equation}
The \emph{edge function} $\gb$ is
\begin{equation}\label{eq:gdef}
 \gb(\alpha):=\hb\bigl(\sin^2\tfrac\alpha2\bigr),\qquad\alpha\in\R .
\end{equation}
It is the entropy of the two weights $\cos^2\frac\alpha2,\sin^2\frac\alpha2$ that a vertex has on the two columns of an edge with angle $\alpha$ (\S\ref{sec:vertex}). The function $\gb$ is even and $\pi$-periodic, $0\le\gb\le1$, $\gb(\alpha)=0$ iff $\alpha\in\pi\Z$, and $\gb(\alpha)=1$ iff $\alpha\in\frac\pi2+\pi\Z$.
The deficit of the binary entropy from $1$ is the function
\begin{equation}\label{eq:phi}
 \varphi(k):=1-\hb\Bigl(\frac{1+k}2\Bigr),\qquad |k|\le1 ,
\end{equation}
studied in Lemma~\ref{lem:series}. Since $\sin^2\frac\alpha2=\frac{1-\cos\alpha}2$, the two functions are related by
\begin{equation}\label{eq:gphi}
 \gb(\alpha)=1-\varphi(\cos\alpha) .
\end{equation}
For a density matrix $\rho$ the von Neumann entropy is
\begin{equation}\label{eq:vN}
 S(\rho)=-\mathrm{Tr}\,\rho\log\rho ,
\end{equation}
and for a bipartite state $\rho_{AB}$ the conditional entropies are
\begin{equation}\label{eq:condent}
 S(A|B)=S(\rho_{AB})-S(\rho_B),\qquad \Hs(X|Y)=\Hs(XY)-\Hs(Y)\ \text{for random variables }X,Y .
\end{equation}
The mutual information of two random variables and the relative entropy of two states are
\begin{equation}\label{eq:MIrel}
 I(W;Y)=\Hs(W)+\Hs(Y)-\Hs(WY),\qquad D(\rho\|\sigma)=\mathrm{Tr}\,\rho(\log\rho-\log\sigma).
\end{equation}
The quantities $\Hs(X|Y)$ and $S(A|B)$ enter the inequality of Berta et al.\ (Theorem~\ref{thm:berta}), and $I(W;Y)$ and $D$ enter the Holevo bound (Lemma~\ref{lem:holevo}).
The collision probability of the measurement in $B$ is
\begin{equation}\label{eq:collprob}
 P_B(\rho)=\sum_k\bigl(p^B_k(\rho)\bigr)^2 ,
\end{equation}
and it is the quantity bounded in Lemma~\ref{lem:coll}.
Finally, for a density matrix $\rho$ the entropic sum of \eqref{eq:SigmaT} is $\Sigma_T(\rho)=\sum_{B\in T}h_B(\rho)$.
Two bases $\{\ket{a_j}\}$, $\{\ket{b_k}\}$ of $\C^4$ are \emph{unbiased} if \eqref{eq:mub} holds with $d=4$, i.e.\ $|\braket{a_j}{b_k}|^2=\frac14$ for all $j,k$.

\paragraph{Known inequalities.} We now collect the three inequalities on which all lower bounds of this paper rest. We first recall the Maassen--Uffink bound for two bases, then the collision bound for several unbiased bases, which we prove because its equality case is needed in Theorem~\ref{thm:IFH}, and finally the bound of Berta et al.\ with its version for mixed states.

\begin{lemma}[Maassen--Uffink \cite{MU88}]\label{lem:MU}
If $B_1=\{\ket{a_j}\}$ and $B_2=\{\ket{b_k}\}$ are orthonormal bases with $c=\max_{j,k}|\braket{a_j}{b_k}|$, then $h_{B_1}+h_{B_2}\ge -2\log c$. For unbiased bases in $\C^4$ this is $\ge 2$.
\end{lemma}

\begin{lemma}[Collision bound: \cite{Lar90,Iva92,SR93} for $L=d+1$, \cite{Aza04,WYM09} for general $L$]\label{lem:coll}
Let $B_1,\dots,B_L$ be pairwise unbiased bases of $\C^d$ and $P_B$ the collision probability \eqref{eq:collprob}. Then $\sum_BP_B\le1+\frac{L-1}d$ and $\sum_Bh_B\ge L\log\frac{dL}{d+L-1}$.
\end{lemma}
We include the proof because Theorem~\ref{thm:IFH} uses its equality case.
\begin{proof}
Let $Y=\ket\psi\!\bra\psi-\frac1d\mathbf 1$, so $\|Y\|_{\mathrm{HS}}^2=1-\frac1d$. The spaces $\mathcal V_B=\mathrm{span}\{\ket{b_k}\!\bra{b_k}-\frac1d\mathbf 1\}$ are mutually orthogonal for unbiased bases, since
$\mathrm{Tr}[(\ket b\!\bra b-\frac1d)(\ket{b'}\!\bra{b'}-\frac1d)]=|\braket b{b'}|^2-\frac1d$, and the projection of $Y$ on $\mathcal V_B$ is $\sum_k(p^B_k-\frac1d)\ket{b_k}\!\bra{b_k}$, of squared norm $P_B-\frac1d$.
Bessel's inequality gives the first claim. By Jensen, $h_B\ge-\log P_B$, with equality iff $p^B$ is constant on its support; by convexity of $-\log$, $\sum_B-\log P_B\ge-L\log\frac{\sum P_B}L$.
\end{proof}

\begin{theorem}[Berta et al.\ \cite{BCCRR10}, with quantum memory; direct proof by Frank--Lieb \cite{FL13}]\label{thm:berta}
Let $\rho_{AB}$ be a state of a quantum system $A=\C^d$ together with a quantum memory $B$ (a finite-dimensional system, possibly correlated or entangled with $A$). Let $B_1=\{\ket{a_j}\}$ and $B_2=\{\ket{b_k}\}$ be orthonormal bases of $\C^d$ with $c=\max_{j,k}|\braket{a_j}{b_k}|$, and let $X_1,X_2$ be the outcomes of measuring $A$ in $B_1$ and in $B_2$. Then
\begin{equation}\label{eq:berta}
 \Hs(X_1|B)+\Hs(X_2|B)\ \ge\ -2\log c+S(A|B),
\end{equation}
where $\Hs(X_i|B)=S(\rho_{X_iB})-S(\rho_B)$ as in \eqref{eq:condent}, $S$ is the von Neumann entropy \eqref{eq:vN}, and $\rho_{X_iB}$ is the state of the classical outcome $X_i$ and of $B$ after the measurement.
\end{theorem}
The memory $B$ models an observer holding a system that may be correlated with $A$. The correction term $S(A|B)$ can be negative when $A$ and $B$ are entangled, and then the bound is weaker than the Maassen--Uffink bound (Lemma~\ref{lem:MU}); if $B$ is uncorrelated with $A$, $S(A|B)=S(A)\ge0$ and the bound is stronger.
Without memory, $B$ trivial, we obtain the version for mixed states used in the rest of the paper.

\begin{corollary}[Berta et al.\ for mixed states]\label{cor:berta}
If $B_1=\{\ket{a_j}\}$ and $B_2=\{\ket{b_k}\}$ are orthonormal bases of $\C^d$ with $c=\max|\braket{a_j}{b_k}|$ and $\sigma$ is a density matrix with von Neumann entropy $S(\sigma)$, then
\begin{equation}\label{eq:bertacor}
 h_{B_1}(\sigma)+h_{B_2}(\sigma)\ \ge\ -2\log c+S(\sigma) .
\end{equation}
\end{corollary}
\begin{proof}
Take $B$ trivial in Theorem~\ref{thm:berta}: then $\Hs(X_i|B)=\Hs(X_i)=h_{B_i}(\sigma)$ and $S(A|B)=S(\sigma)$.
\end{proof}
\begin{remark}\label{rem:mixed}
We minimise $\Sigma_T$ over pure states (by \eqref{eq:purereduction}), so one may ask why an inequality for mixed states is needed. Mixed states enter in two different ways.
In \S\ref{sec:frame}, writing $\C^4\simeq\C^2\otimes\C^2$, an entangled pure state of the two qubits has \emph{mixed reduced states on a smaller system}, $\C^2$, and the entropy $S$ of these states is exactly what compensates the loss of the Holevo bound.
In \S\ref{sec:five-skel} no subsystem is involved. For real bases the pure state $\ket\psi\!\bra\psi$ can be replaced by the mixed state $\sigma=\mathrm{Re}\ket\psi\!\bra\psi$ on the \emph{same} space $\C^4$, a density matrix of rank at most $2$ obtained by discarding the phase information that real bases cannot see, without changing any entropy; the term $S(\sigma)$ of \eqref{eq:bertacor} is then a gain.
\end{remark}

\paragraph{The binary entropy.} We prove Lemma~\ref{lem:series} here, before the main results, because the bound $\hb(p)\ge4p(1-p)$ and the convexity of $t\mapsto\varphi(\sqrt t)$ are used in four later arguments: in Lemma~\ref{lem:Fedge}, in the Pauli inequalities of Lemma~\ref{lem:pauli} (hence in Proposition~\ref{prop:open4} and Theorem~\ref{thm:five5}), in the estimates of Theorems~\ref{thm:tri} and~\ref{thm:cycle}, and in Lemma~\ref{lem:FJK4} of the Appendix.

\begin{lemma}[Binary entropy near $\frac12$]\label{lem:series}
For $|k|\le1$ let $\varphi(k)$ be the function \eqref{eq:phi}. Then
\[
 \varphi(k)=\frac1{2\ln2}\sum_{n\ge1}\frac{k^{2n}}{n(2n-1)} .
\]
Consequently: (i) $\varphi(k)\le k^2$, with equality iff $k\in\{0,\pm1\}$; equivalently $\hb(p)\ge4p(1-p)$, with equality iff $p\in\{0,\frac12,1\}$;
(ii) $\varphi(\sin\phi)+\varphi(\cos\phi)\le1$ for every $\phi$; (iii) $t\mapsto\varphi(\sqrt t)$ is strictly convex on $[0,1]$.
\end{lemma}
\begin{proof}
$\ln2\cdot\varphi(k)=\frac12[(1+k)\ln(1+k)+(1-k)\ln(1-k)]$. The bracket vanishes at $k=0$ and has derivative $\ln\frac{1+k}{1-k}=2\sum_{n\ge1}\frac{k^{2n-1}}{2n-1}$; integrating gives
$\sum_{n\ge1}\frac{k^{2n}}{n(2n-1)}$, and at $k=1$ the value $2\ln2$, so $\sum_{n\ge1}\frac1{n(2n-1)}=2\ln2$. (i) follows from $k^{2n}\le k^2$, with equality for all $n$ iff $k^2\in\{0,1\}$.
(ii) With $w=\sin^2\phi$ the sum is $\frac1{2\ln2}\sum_n\frac{w^n+(1-w)^n}{n(2n-1)}\le\frac1{2\ln2}\sum_n\frac1{n(2n-1)}=1$.
(iii) $\varphi(\sqrt t)$ is a power series in $t$ with positive coefficients and a nonzero coefficient of $t^2$.
\end{proof}

\subsection{The vertex basis}\label{sec:vertex}

The bases $H,J,K$ share a structure that does not depend on $\theta$. Each of them splits $\C^4$ into two orthogonal planes and has two columns in each plane; changing one angle rotates the two columns inside one plane and leaves the rest of the basis unchanged.
All six planes that occur are spanned by two vectors of the same real orthonormal basis. We first state this in terms of linear algebra, work out one example, and only then draw the tetrahedron.

\paragraph{Linear algebra: the matrix $V$ and the change of basis.} The \emph{vertex basis} is $v_{\mathrm A}=\tfrac12(1,-1,-1,-1)$, $v_{\mathrm B}=\tfrac12(1,1,-1,1)$, $v_{\mathrm C}=\tfrac12(1,1,1,-1)$, $v_{\mathrm D}=\tfrac12(1,-1,1,1)$, and we denote by $V$ the real $4\times4$ matrix with these columns,
\begin{equation}\label{eq:Vmatrix}
 V=(v_{\mathrm A}\ v_{\mathrm B}\ v_{\mathrm C}\ v_{\mathrm D})=\frac12\begin{pmatrix}1&1&1&1\\-1&1&1&-1\\-1&-1&1&1\\-1&1&-1&1\end{pmatrix},\qquad V^{-1}=V^{\mathsf T}.
\end{equation}
We also write $V$ for the orthonormal basis formed by the columns of this matrix, so that $h_V$ is the entropy of the measurement in the vertex basis. Since $V$ is real orthogonal, the coordinates of a basis $B$ (a unitary matrix whose columns are the $b_k$) in the vertex basis are the entries of $B_V:=V^{\mathsf T}B$, that is $(B_V)_{\nu k}=\braket{v_\nu}{b_k}$. Then
\begin{equation}\label{eq:changebasis}
 B_V:=V^{\mathsf T}B,\qquad B=V\,B_V,\qquad B_1^\dagger B_2=(V^{\mathsf T}B_1)^\dagger(V^{\mathsf T}B_2)=B_{1,V}^\dagger B_{2,V},
\end{equation}
for $B,B_1,B_2\in\{I,F,H,J,K\}$,
where the last identity is $B_1^\dagger B_2=B_1^\dagger VV^{\mathsf T}B_2$. So the overlaps between two bases, which decide whether they are unbiased, can be computed in the vertex basis; Table~\ref{tab:V} lists the entries $2\braket{b_k}{v_\nu}$, the complex conjugates of $2(B_V)_{\nu k}$.

\paragraph{Worked example: $V^{\mathsf T}J_4(r,s)$.} The columns of $J_4(r,s)$ are $j_0=\frac12(1,E_r,-1,E_r)$, $j_1=\frac12(1,-E_r,-1,-E_r)$, $j_2=\frac12(1,E_s,1,-E_s)$, $j_3=\frac12(1,-E_s,1,E_s)$. Taking the scalar products with the rows of $V^{\mathsf T}$ one finds
\begin{equation}\label{eq:VTJ}
 V^{\mathsf T}J_4(r,s)=\frac12\begin{pmatrix}1-E_r&1+E_r&0&0\\ 1+E_r&1-E_r&0&0\\ 0&0&1+E_s&1-E_s\\ 0&0&1-E_s&1+E_s\end{pmatrix},
\end{equation}
with rows indexed by $\mathrm A,\mathrm B,\mathrm C,\mathrm D$ and columns by $j_0,\dots,j_3$. The matrix has two $2\times2$ blocks, on the rows $(\mathrm A,\mathrm B)$ and $(\mathrm C,\mathrm D)$: the columns $j_0,j_1$ lie in $\mathrm{span}(v_{\mathrm A},v_{\mathrm B})$ and the columns $j_2,j_3$ in $\mathrm{span}(v_{\mathrm C},v_{\mathrm D})$.
For the first block use $\frac{1+E_r}2=e^{\iu r/2}\cos\frac r2$ and $\frac{1-E_r}2=-\iu e^{\iu r/2}\sin\frac r2$:
\[
 j_0=e^{\iu r/2}\Bigl(-\iu\sin\tfrac r2\,v_{\mathrm A}+\cos\tfrac r2\,v_{\mathrm B}\Bigr),\qquad j_1=e^{\iu r/2}\Bigl(\cos\tfrac r2\,v_{\mathrm A}-\iu\sin\tfrac r2\,v_{\mathrm B}\Bigr).
\]
Up to the global phase $e^{\iu r/2}$, and up to the order of the two columns, these are the columns of $e^{-\iu r\sigma_x/2}=\begin{pmatrix}\cos\frac r2&-\iu\sin\frac r2\\-\iu\sin\frac r2&\cos\frac r2\end{pmatrix}$ acting on the coordinates $(v_{\mathrm A},v_{\mathrm B})$: the angle $r$ rotates the two columns inside the plane of $v_{\mathrm A},v_{\mathrm B}$. In compact form, with $R(\alpha):=\frac12\begin{pmatrix}1+E_\alpha&1-E_\alpha\\1-E_\alpha&1+E_\alpha\end{pmatrix}=e^{\iu\alpha/2}e^{-\iu\alpha\sigma_x/2}$, the blocks of \eqref{eq:VTJ} are $R(r)\sigma_x$ on $(\mathrm A,\mathrm B)$ and $R(s)$ on $(\mathrm C,\mathrm D)$.
Two limiting cases are used throughout; a generic angle shows how they are connected.
\begin{itemize}
\item $r=0$ (\emph{closed edge}): $E_r=1$, so $j_0=v_{\mathrm B}$ and $j_1=v_{\mathrm A}$; the columns of the basis in this plane are the vertices themselves.
\item $r=\frac\pi2$ (\emph{balanced edge}): $E_r=\iu$, so $j_0=\frac{e^{-\iu\pi/4}}{\sqrt2}(v_{\mathrm A}+\iu v_{\mathrm B})$ and $j_1=\frac{e^{\iu\pi/4}}{\sqrt2}(v_{\mathrm A}-\iu v_{\mathrm B})$; the columns are, up to phases, $(v_{\mathrm A}\pm\iu v_{\mathrm B})/\sqrt2$.
\item $r=\frac\pi3$ (a generic edge): $j_0=e^{\iu\pi/6}\bigl(-\frac\iu2v_{\mathrm A}+\frac{\sqrt3}2v_{\mathrm B}\bigr)$ and $j_1=e^{\iu\pi/6}\bigl(\frac{\sqrt3}2v_{\mathrm A}-\frac\iu2v_{\mathrm B}\bigr)$. The vertex $v_{\mathrm A}$ has probabilities $(\frac14,\frac34,0,0)$ in $J$, so $h_J(v_{\mathrm A})=\gb(\frac\pi3)=\hb(\frac14)\approx0.811$: the entropy interpolates continuously between $0$ at $r=0$ and $1$ at $r=\frac\pi2$.
\end{itemize}
The bases $K_4(t,u)$ and $H_4(y,z)$ have the same structure on other pairs of vertices (read off Table~\ref{tab:V}): in the notation above,
\begin{equation}\label{eq:VTKH}
\begin{aligned}
 V^{\mathsf T}K_4(t,u)&:\ R(t)\sigma_x\ \text{on rows }(\mathrm A,\mathrm C),\ \ R(u)\ \text{on rows }(\mathrm B,\mathrm D);\\
 V^{\mathsf T}H_4(y,z)&:\ R(y)\ \text{on rows }(\mathrm B,\mathrm C),\ \ R(z)\sigma_x\ \text{on rows }(\mathrm A,\mathrm D),
\end{aligned}
\end{equation}
the first block acting on the columns $0,1$ and the second on the columns $2,3$. So $K_4$ splits $\C^4$ into the planes $\mathrm{span}(v_{\mathrm A},v_{\mathrm C})$ and $\mathrm{span}(v_{\mathrm B},v_{\mathrm D})$, and $H_4$ into $\mathrm{span}(v_{\mathrm B},v_{\mathrm C})$ and $\mathrm{span}(v_{\mathrm A},v_{\mathrm D})$. For example, in full,
\begin{equation}\label{eq:VTK}
 V^{\mathsf T}K_4(t,u)=\frac12\begin{pmatrix}1-E_t&1+E_t&0&0\\ 0&0&1+E_u&1-E_u\\ 1+E_t&1-E_t&0&0\\ 0&0&1-E_u&1+E_u\end{pmatrix}.
\end{equation}
In this matrix the two $2\times2$ blocks occupy the non-adjacent rows $(\mathrm A,\mathrm C)$ and $(\mathrm B,\mathrm D)$. No ordering of $\mathrm A,\mathrm B,\mathrm C,\mathrm D$ makes $H$, $J$ and $K$ all block diagonal with adjacent blocks, since the three pairings $\mathrm{AB}|\mathrm{CD}$, $\mathrm{AC}|\mathrm{BD}$, $\mathrm{AD}|\mathrm{BC}$ are different and a linear order has only one pairing of the form ``first two $|$ last two''; this is why the natural picture is a tetrahedron, which has all three pairings, and not a line.

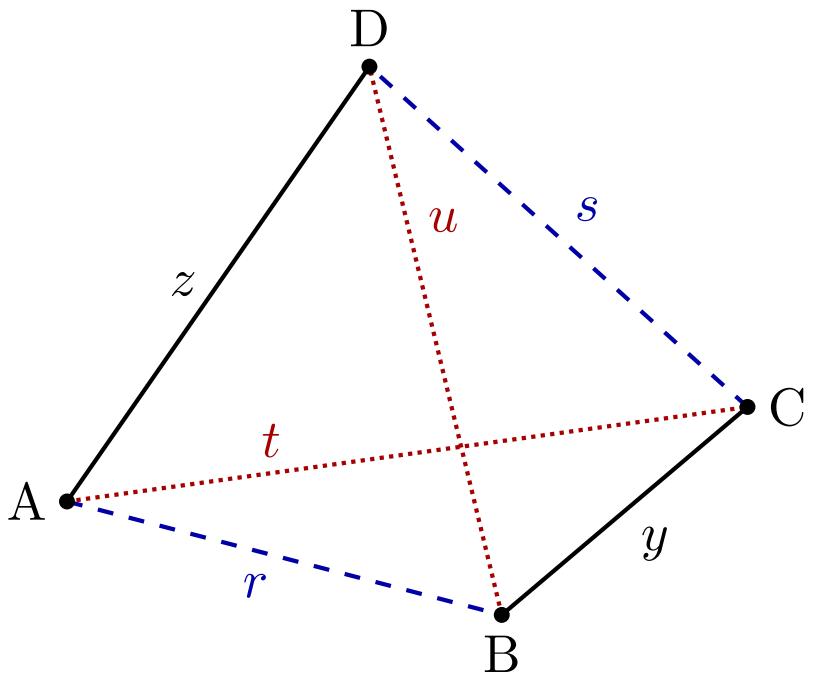
\begin{figure}[ht]\centering
\begin{tikzpicture}[scale=1.25,
  every node/.style={font=\small},
  Hst/.style={thick,black},
  Jst/.style={thick,dashed,blue!65!black},
  Kst/.style={thick,densely dotted,red!65!black}]
 \coordinate (A) at (0,0); \coordinate (B) at (2.3,-0.6); \coordinate (C) at (3.6,0.5); \coordinate (D) at (1.6,2.3);
 \draw[Jst] (A) -- node[below left=-1pt] {$r$} (B);
 \draw[Jst] (C) -- node[above right=-1pt] {$s$} (D);
 \draw[Kst] (A) -- node[pos=0.3,above=-1pt] {$t$} (C);
 \draw[Kst] (B) -- node[pos=0.72,right] {$u$} (D);
 \draw[Hst] (A) -- node[left] {$z$} (D);
 \draw[Hst] (B) -- node[below right=-1pt] {$y$} (C);
 \foreach \p/\a in {A/left,B/below,C/right,D/above} \fill (\p) circle (1.2pt) node[\a] {$\mathrm\p$};
\end{tikzpicture}
\caption{The vertex basis drawn as a tetrahedron. This is a combinatorial picture, not a geometric tetrahedron in $\C^4$: each vertex $P$ stands for the real basis vector $v_P$, each edge $PQ$ for the plane $\Pi_{PQ}=\mathrm{span}(v_P,v_Q)$, and the label on an edge is the angle $\alpha$ of the rotation $e^{-\iu\alpha\sigma_x/2}$ in that plane (Table~\ref{tab:dict}). Two opposite edges form a matching, which is one of the bases $H,J,K$: solid black for $H$ (angles $y$ on $\mathrm{BC}$, $z$ on $\mathrm{AD}$), dashed blue for $J$ ($r$ on $\mathrm{AB}$, $s$ on $\mathrm{CD}$), dotted red for $K$ ($t$ on $\mathrm{AC}$, $u$ on $\mathrm{BD}$). The three edges at a vertex form its star.}\label{fig:tetra}
\end{figure}

\paragraph{The tetrahedron: a combinatorial picture.} The tetrahedron of Figure~\ref{fig:tetra} is a graph that records this decomposition of $\C^4$ into planes; it is not a geometric tetrahedron in $\C^4$. A pair of vertices is an \emph{edge}, and the plane it spans carries one angle. Each of $H,J,K$ uses two opposite edges: $J$ uses $\mathrm{AB}$ (angle $r$) and $\mathrm{CD}$ ($s$), $K$ uses $\mathrm{AC}$ ($t$) and $\mathrm{BD}$ ($u$), $H$ uses $\mathrm{AD}$ ($z$) and $\mathrm{BC}$ ($y$). Table~\ref{tab:dict} translates between the picture and the linear algebra.
We call $H,J,K$ the \emph{edge bases}, and a pair of opposite edges a \emph{matching}; the two edges of a matching contain every vertex once. We denote a matching by the letter of its basis.
Two edges of different matchings share exactly one vertex. The three edges at a vertex form its \emph{star}; $\alpha_e$ is the angle of an edge $e$, and for a matching $M$ and a vertex $\nu$, $\alpha_M(\nu)$ is the angle of the $M$-edge at $\nu$.

\begin{table}[ht]\centering\small
\begin{tabular}{@{}p{0.27\textwidth}p{0.66\textwidth}@{}}
\toprule
Combinatorial object & Meaning in $\C^4$\\
\midrule
Vertex $P\in\{\mathrm A,\mathrm B,\mathrm C,\mathrm D\}$ & the real basis vector $v_P$ (column $P$ of $V$)\\
Edge $PQ$ & the plane $\Pi_{PQ}:=\mathrm{span}(v_P,v_Q)$\\
Angle $\alpha$ on $PQ$ & the angle of the rotation $e^{-\iu\alpha\sigma_x/2}$ of $(v_P,v_Q)$ inside $\Pi_{PQ}$\\
Matching ($H$, $J$ or $K$) & the orthogonal decomposition $\C^4=\Pi_{PQ}\oplus\Pi_{RS}$ into two opposite planes, with two columns of the basis in each:\\
 & $J:\ \Pi_{\mathrm{AB}}(r)\oplus\Pi_{\mathrm{CD}}(s)$\\
 & $K:\ \Pi_{\mathrm{AC}}(t)\oplus\Pi_{\mathrm{BD}}(u)$\\
 & $H:\ \Pi_{\mathrm{AD}}(z)\oplus\Pi_{\mathrm{BC}}(y)$\\
Star of the vertex $\nu$ & the three edges, one for each of $H,J,K$, whose planes contain $v_\nu$:\\
 & $\mathrm A:(r,t,z)$, $\mathrm B:(r,u,y)$, $\mathrm C:(s,t,y)$, $\mathrm D:(s,u,z)$\\
\bottomrule
\end{tabular}
\caption{Dictionary between the tetrahedron of Figure~\ref{fig:tetra} and the vertex basis.}\label{tab:dict}
\end{table}

\begin{lemma}[Columns of the edge bases]\label{lem:edge}
For every $\theta$:
(1) each column of an edge basis lies in the plane of one of its two edges; if $PQ$ is an edge with angle $\alpha$, the two columns in the plane of $PQ$ are, up to phases and order,
\[
 \cos\tfrac\alpha2\,v_P-\iu\sin\tfrac\alpha2\,v_Q,\qquad -\iu\sin\tfrac\alpha2\,v_P+\cos\tfrac\alpha2\,v_Q ,
\]
that is, the pair $(v_P,v_Q)$ rotated by $e^{-\iu\alpha\sigma_x/2}$. The two coordinates of each column have a purely imaginary ratio, or one of them vanishes.
(2) A vertex $v_\nu$ is a column of the edge basis $M$ iff $\alpha_M(\nu)\in\pi\Z$. A state that is a column of two different edge bases $M,M'$ is the vertex $v_\nu$ shared by the two edges, and $\alpha_M(\nu),\alpha_{M'}(\nu)\in\pi\Z$.
(3) $V$ is unbiased with $I$ and with $F$: $|\braket{e_k}{v_\nu}|^2=|\braket{f_k}{v_\nu}|^2=\frac14$ for all $k,\nu$ and all $x$.
\end{lemma}
\begin{proof}
(1) and (3): read off Table~\ref{tab:V}. On an edge the coordinates of a column are $\frac12(1+E_\alpha)=e^{\iu\alpha/2}\cos\frac\alpha2$ and $\frac12(1-E_\alpha)=-\iu e^{\iu\alpha/2}\sin\frac\alpha2$, in one order or the other.
(2) By (1), a vertex is a column iff $\sin\frac\alpha2=0$ or $\cos\frac\alpha2=0$. Columns of different edge bases lie on edges of different matchings, which share exactly one vertex; a common column lies in the span of both edges, so it is that vertex.
\end{proof}
So at a \emph{closed} edge, with angle in $\pi\Z$, the two columns are the vertices themselves, and at a \emph{balanced} edge, with angle in $\frac\pi2+\pi\Z$, they are $(v_P\mp\iu v_Q)/\sqrt2$. A generic edge is neither. A vertex has a \emph{closed star} if its three edges are closed. We write $\dpi\alpha=\mathrm{dist}(\alpha,\pi\Z)$.

\begin{table}[ht]\centering\small
\[
\begin{array}{c|cccc}
 2F^\dagger V & \mathrm A&\mathrm B&\mathrm C&\mathrm D\\\hline
 0&-1&1&1&1\\ 1&1&1&1&-1\\ 2&1&\iu\bar E_x&-\iu\bar E_x&1\\ 3&1&-\iu\bar E_x&\iu\bar E_x&1
\end{array}\qquad
\begin{array}{c|cccc}
 2H^\dagger V & \mathrm A&\mathrm B&\mathrm C&\mathrm D\\\hline
 0&0&1+\bar E_y&1-\bar E_y&0\\ 1&0&1-\bar E_y&1+\bar E_y&0\\ 2&1-\bar E_z&0&0&1+\bar E_z\\ 3&1+\bar E_z&0&0&1-\bar E_z
\end{array}
\]
\[
\begin{array}{c|cccc}
 2J^\dagger V & \mathrm A&\mathrm B&\mathrm C&\mathrm D\\\hline
 0&1-\bar E_r&1+\bar E_r&0&0\\ 1&1+\bar E_r&1-\bar E_r&0&0\\ 2&0&0&1+\bar E_s&1-\bar E_s\\ 3&0&0&1-\bar E_s&1+\bar E_s
\end{array}\qquad
\begin{array}{c|cccc}
 2K^\dagger V & \mathrm A&\mathrm B&\mathrm C&\mathrm D\\\hline
 0&1-\bar E_t&0&1+\bar E_t&0\\ 1&1+\bar E_t&0&1-\bar E_t&0\\ 2&0&1+\bar E_u&0&1-\bar E_u\\ 3&0&1-\bar E_u&0&1+\bar E_u
\end{array}
\]
\caption{The overlaps $2\braket{b_k}{v_\nu}$ for $B=F,H,J,K$ (row $k$, column $\nu$). For $I$ they are the coefficients $\pm1$ of the vectors $e_k$ in \eqref{eq:ek}.}\label{tab:V}
\end{table}

\paragraph{Passing between bases via $V$.} We now compute explicitly how the bases are expressed in the vertex basis, using \eqref{eq:changebasis}.

(a) \emph{$I\leftrightarrow V$.} Since $V^{\mathsf T}I=V^{\mathsf T}$, the coordinates of $e_k$ in the vertex basis are the $k$-th row of $V$ in \eqref{eq:Vmatrix}, that is
\begin{equation}\label{eq:ek}
\begin{aligned}
 e_0&=\tfrac12(v_{\mathrm A}+v_{\mathrm B}+v_{\mathrm C}+v_{\mathrm D}), & e_1&=\tfrac12(-v_{\mathrm A}+v_{\mathrm B}+v_{\mathrm C}-v_{\mathrm D}),\\
 e_2&=\tfrac12(-v_{\mathrm A}-v_{\mathrm B}+v_{\mathrm C}+v_{\mathrm D}), & e_3&=\tfrac12(-v_{\mathrm A}+v_{\mathrm B}-v_{\mathrm C}+v_{\mathrm D}),
\end{aligned}
\end{equation}
and $I=VV^{\mathsf T}$. The signs $\pm1$ form a pattern on the matchings: $e_1$ is $+1$ on $\{\mathrm B,\mathrm C\}$ and $-1$ on $\{\mathrm A,\mathrm D\}$ (the two edges of $H$), $e_2$ is $-1$ on $\{\mathrm A,\mathrm B\}$ and $+1$ on $\{\mathrm C,\mathrm D\}$ (the edges of $J$), and $e_3$ is $-1$ on $\{\mathrm A,\mathrm C\}$ and $+1$ on $\{\mathrm B,\mathrm D\}$ (the edges of $K$), while $e_0$ is $+1$ on all vertices.

(b) \emph{$F(x)\leftrightarrow V$.} Row $0$ of $2F^\dagger V$ in Table~\ref{tab:V} is $(-1,1,1,1)$ and row $2$ is $(1,\iu\bar E_x,-\iu\bar E_x,1)$, so, taking complex conjugates,
\[
 f_0=\tfrac12\bigl(-v_{\mathrm A}+v_{\mathrm B}+v_{\mathrm C}+v_{\mathrm D}\bigr),\qquad f_2=\tfrac12\bigl(v_{\mathrm A}-\iu E_xv_{\mathrm B}+\iu E_xv_{\mathrm C}+v_{\mathrm D}\bigr).
\]
All entries of $2F^\dagger V$ have modulus $1$ for every $x$ (they are $\pm1$ or $\pm\iu\bar E_x$), hence $|\braket{f_k}{v_\nu}|^2=\frac14$ for all $k,\nu$ and all $x$, which is Lemma~\ref{lem:edge}(3).

(c) \emph{Between two edge bases, $J\leftrightarrow K$.} By \eqref{eq:changebasis}, $\braket{j_a}{k_b}=\sum_\nu\braket{j_a}{v_\nu}\braket{v_\nu}{k_b}$. The column $j_0$ lies in $\Pi_{\mathrm{AB}}$ and $k_0$ in $\Pi_{\mathrm{AC}}$, and $\Pi_{\mathrm{AB}}\cap\Pi_{\mathrm{AC}}=\mathrm{span}(v_{\mathrm A})$, so only the vertex $\mathrm A$ contributes. With \eqref{eq:VTJ} and its analogue for $K$ in \eqref{eq:VTKH},
\[
 \braket{j_0}{k_0}=\braket{j_0}{v_{\mathrm A}}\braket{v_{\mathrm A}}{k_0}=\tfrac14\bigl(1-\bar E_r\bigr)\bigl(1-E_t\bigr),\qquad |\braket{j_0}{k_0}|^2=\sin^2\tfrac r2\,\sin^2\tfrac t2 .
\]
This is the computation behind the remark after Lemma~\ref{lem:mu}: the overlap of two columns of different edge bases is a product of one factor for each basis, and it equals $\frac12\cdot\frac12$ for all columns, i.e.\ $J$ and $K$ are unbiased, iff the four angles lie in $\frac\pi2+\pi\Z$. It is also the mechanism of Lemma~\ref{lem:edge}(2): a column common to two edge bases must be the shared vertex, which requires $r\in\pi\Z$ and $t\in\pi\Z$ in this example. Three checks of the formula:
\emph{closed edges} $r=t=0$: $j_1=k_1=v_{\mathrm A}$ and $|\braket{j_1}{k_1}|^2=\cos^2\frac r2\cos^2\frac t2=1$;
\emph{balanced edges} $r=t=\frac\pi2$: every overlap between columns of $J$ and $K$ meeting at one vertex is a product of two factors $\frac12$ (each $\sin^2\frac\pi4$ or $\cos^2\frac\pi4$), i.e.\ $\frac14$, the unbiasedness;
\emph{opposite edges of one matching}: $j_0\in\Pi_{\mathrm{AB}}$ and $j_2\in\Pi_{\mathrm{CD}}$ with $\Pi_{\mathrm{AB}}\perp\Pi_{\mathrm{CD}}$, so $\braket{j_0}{j_2}=0$, as it must for columns of the same basis (the sum over vertices is empty, by \eqref{eq:VTJ}).

\paragraph{Permuting the vertices.} Let $U$ be the real orthogonal map with $Uv_\nu=v_{\pi(\nu)}$ for a permutation $\pi$ of $\{\mathrm A,\mathrm B,\mathrm C,\mathrm D\}$. It maps $I$ to itself up to signs and order, because $e_0$ is constant on the vertices and $\pm e_1,\pm e_2,\pm e_3$ are the sign patterns of the three matchings.
By Lemma~\ref{lem:edge}(1), whose pair of columns does not depend on the order of $P,Q$, it maps the columns on an edge with angle $\alpha$ to the columns on the image edge with the same angle; so it permutes $H,J,K$ and moves the angles with the edges.
For every $x$ the permutations $(\mathrm{AD})$, $(\mathrm{BC})$ and their product fix $F$ up to order (Table~\ref{tab:V}): $(\mathrm{BC})$ is the symmetry $J\leftrightarrow K$ above (for instance, the transposition $(\mathrm{BC})$ sends the edge $\mathrm{AB}$, with angle $r$, to $\mathrm{AC}$, and $\mathrm{CD}$ ($s$) to $\mathrm{BD}$, and the other way round; it fixes $\mathrm{AD}$ ($z$) and $\mathrm{BC}$ ($y$), so $H$ is unchanged and $J(r,s)$ goes to $K(t,u)$ with $(t,u)=(r,s)$), and $(\mathrm{AD})(\mathrm{BC})$ gives $q_T(x,y,z,r,s,t,u)=q_T(x,y,z,s,r,u,t)$ for every $T$.
At $x\in\frac\pi2+\pi\Z$ each row of $2F^\dagger V$ has exactly one entry $-1$ and three entries $1$, so every permutation fixes $F$ up to order, and $q$ is invariant under the $24$ permutations of the vertices acting on the six edges.

\paragraph{Vertices.} By Lemma~\ref{lem:edge}(1), $v_P=\cos\frac\alpha2\,(\cos\frac\alpha2\,v_P-\iu\sin\frac\alpha2\,v_Q)+\iu\sin\frac\alpha2\,(-\iu\sin\frac\alpha2\,v_P+\cos\frac\alpha2\,v_Q)$, so in the basis of the edge $PQ$ the vertex has weights $\cos^2\frac\alpha2$ and $\sin^2\frac\alpha2$ on the two columns of $PQ$ and $0$ on the other two. With Lemma~\ref{lem:edge}(3),
\begin{equation}\label{eq:vertexcost}
 h_I(v_\nu)=h_F(v_\nu)=2,\qquad h_M(v_\nu)=\gb(\alpha_M(\nu)),\quad M\in\{H,J,K\},
\end{equation}
and $\Sigma_T(v_\nu)=2\,|T\cap\{I,F\}|+\sum_{M\in T\cap\{H,J,K\}}\gb(\alpha_M(\nu))$.

\paragraph{Example: reading the entropy at a vertex.} The vertex $v_{\mathrm A}$ has star $(r,t,z)$. By \eqref{eq:vertexcost} it has entropy $2$ in $I$ and in $F$ (parts (a), (b) above: all overlaps have modulus $\frac12$) and, in each edge basis, the entropy $\gb$ of its edge there: $z$ for $H$ (edge $\mathrm{AD}$), $r$ for $J$ ($\mathrm{AB}$), $t$ for $K$ ($\mathrm{AC}$). For all five bases
\[
 \Sigma(v_{\mathrm A})=2+2+\gb(z)+\gb(r)+\gb(t),
\]
which is $4$ when the star of $\mathrm A$ is closed and $7$ when it is balanced; the same reading applies to every vertex and every subset of the bases. Two comparisons, checked by direct computation.
\begin{enumerate}
\item[(i)] Take $(r,s,t,u,y,z)=(0,\frac\pi2,0,\frac\pi2,\frac\pi2,0)$ and any $x$. Only the star of $\mathrm A$ is closed: $\Sigma(v_{\mathrm A})=4+0+0+0=4$, while the stars $(r,u,y)$, $(s,t,y)$, $(s,u,z)$ of $\mathrm B,\mathrm C,\mathrm D$ each contain one closed and two balanced edges, so $\Sigma(v_{\mathrm B})=\Sigma(v_{\mathrm C})=\Sigma(v_{\mathrm D})=4+0+1+1=6$.
\item[(ii)] Take $r=t=0$ and $z=\frac\pi2$, so that $\Sigma(v_{\mathrm A})=4+0+0+1=5$ and, for the three bases $I,F,H$, $\Sigma_{IFH}(v_{\mathrm A})=2+2+\gb(z)=5$. The midpoint $\psi=(v_{\mathrm A}+v_{\mathrm D})/\sqrt2$ of the edge $\mathrm{AD}$ of $H$ has $h_I=h_F=h_H=1$ (Lemma~\ref{lem:mid}(3)), hence $\Sigma_{IFH}(\psi)=3$: on $I,F,H$ the midpoint wins (a vertex costs at least $2+2=4$ there). On all five bases, $\Sigma(\psi)=3+h_J+h_K$ with $h_J=1+\frac12[\gb(r)+\gb(s)]\ge1$ and $h_K=1+\frac12[\gb(t)+\gb(u)]\ge1$ (Lemma~\ref{lem:mid}(1)), so $\Sigma(\psi)\ge5$, whereas a vertex with at least two closed edges costs at most $4+1=5$: such a vertex is never worse than this midpoint.
\end{enumerate}

\paragraph{Edge midpoints.} At the other extreme is a state $(v_P+wv_Q)/\sqrt2$, $|w|=1$, halfway along an edge. We need the entropy of $F$ on the edges of $J$ and $K$.

We next prove Lemma~\ref{lem:Fedge}, which gives the entropy of $F$ on the edges of $J$ and $K$, where $F$ is in general not unbiased with the edge basis. It is used to compute the midpoint entropies of Lemma~\ref{lem:mid}, and in the equality cases of Theorem~\ref{thm:edge3} for $FHJ$ and $FJK$.

\begin{lemma}[$F$ on an edge of $J$ or $K$]\label{lem:Fedge}
Let $\psi=c_Pv_P+c_Qv_Q$ with $PQ\in\{\mathrm{AB},\mathrm{CD},\mathrm{AC},\mathrm{BD}\}$, $p=|c_P|^2$ and $w=2\bar c_Pc_Q$, so $|w|^2=4p(1-p)$. Then, up to order,
$p^F=\bigl(\frac{1-k_1}4,\frac{1+k_1}4,\frac{1+k_2}4,\frac{1-k_2}4\bigr)$ with $k_1=\mathrm{Re}\,w$ and $k_2=\mathrm{Re}(\iu e^{\mp\iu x}w)$, with the upper sign on $\mathrm{AB},\mathrm{AC}$ and the lower sign on $\mathrm{CD},\mathrm{BD}$; hence
$h_F=1+\frac12\bigl[\hb(\frac{1+k_1}2)+\hb(\frac{1+k_2}2)\bigr]$. If moreover $p\in(0,1)$ and $c_Q/c_P$ is purely imaginary, then $h_F(\psi)+\hb(p)\ge2+2p(1-p)>2$.
\end{lemma}
\begin{proof}
For $\mathrm{AB}$, Table~\ref{tab:V} gives $2\braket{f_k}\psi=c_Q-c_P,\ c_P+c_Q,\ c_P+\iu\bar E_xc_Q,\ c_P-\iu\bar E_xc_Q$, whose squared moduli are $1-k_1,1+k_1,1\pm k_2$ with $k_2=\mathrm{Re}(\iu e^{-\iu x}w)$;
the other edges are read off in the same way. Grouping the outcomes in pairs gives $h_F$. If $c_Q/c_P$ is imaginary then $k_1=0$, $k_2^2\le|w|^2$, and by Lemma~\ref{lem:series}(i)
$h_F\ge\frac32+\frac12(1-k_2^2)\ge2-\frac{|w|^2}2$, while $\hb(p)\ge4p(1-p)=|w|^2$.
\end{proof}

Lemma~\ref{lem:mid} gives the entropies at the second family of explicit states, the midpoints of the edges. It provides the upper bounds of Propositions~\ref{thm:IFHM} and~\ref{prop:IFJK}, the minimisers of Theorem~\ref{thm:five5} and the states attaining $q=6$ in Theorem~\ref{thm:cycle}.

\begin{lemma}[Edge midpoints]\label{lem:mid}
Let $\psi=(v_P+wv_Q)/\sqrt2$ with $|w|=1$, where $PQ$ is an edge of the matching $M$.
(1) For each matching $M'\ne M$, $h_{M'}(\psi)=1+\frac12[\gb(\alpha_{M'}(P))+\gb(\alpha_{M'}(Q))]$.
(2) If $w$ is real, $h_M(\psi)=1$ for every value of the angle of $PQ$.
(3) The entropies in $I$ and $F$ are
\[
\begin{array}{lccc}
 & h_I & h_F\ (M=H) & h_F\ (M\in\{J,K\})\\\hline
 w=\pm1 & 1 & 1 & 1+\frac12\hb\bigl(\frac{1+\sin x}2\bigr)\\[2pt]
 w=\pm\iu & 2 & 2 & \frac32+\frac12\hb\bigl(\frac{1+\cos x}2\bigr)
\end{array}
\]
\end{lemma}
\begin{proof}
(1) $P,Q$ lie on different edges of $M'$, each with weight $\frac12$; by Lemma~\ref{lem:edge}(1) the $M'$-distribution on such an edge is $\frac12(\cos^2\frac\alpha2,\sin^2\frac\alpha2)$.
(2) By Lemma~\ref{lem:edge}(1) the overlaps of $\psi$ with the two $M$-columns on $PQ$ are $\frac1{\sqrt2}|\cos\frac\alpha2+\iu w\sin\frac\alpha2|$ and $\frac1{\sqrt2}|w\cos\frac\alpha2+\iu\sin\frac\alpha2|$, both equal to $\frac1{\sqrt2}$ for real $w$.
(3) The entries of $2(v_P+wv_Q)$ in the basis $I$ are $\pm1\pm w$, with two of each sign pattern.
For $M=H$, Table~\ref{tab:V} gives $p^F=\frac{|1-w|^2}8(1,1,0,0)+\frac{|1+w|^2}8(0,0,1,1)$ up to order; for $M\in\{J,K\}$ use Lemma~\ref{lem:Fedge} with $k_1=\pm\mathrm{Re}\,w$, $k_2=\mp\sin x$ or $\mp\cos x$.
\end{proof}

So a vertex costs $2$ in each of $I,F$ and $\gb(\alpha)\le1$ in each edge basis, while a midpoint of an $H$-edge with $w=\pm1$ costs $1$ in each of $I,F,H$ and at least $1$ in each of $J,K$.
For five bases a vertex gives $4$ plus the cost of its star, and such a midpoint at least $5$; for $I,F,H$ a midpoint gives $3$ and a vertex at least $4$.

\subsection{Unbiased pairs and the pairing lemma}\label{sec:pairs}

The next lemma says exactly when two of the five bases are unbiased. This is the hypothesis of the pairing lemma (Lemma~\ref{lem:pair}) and of the collision bound (Lemma~\ref{lem:coll}), and it enters Theorem~\ref{thm:IFH} and, through the two numbers defined in the lemma that measure how far $F$ is from being unbiased with $J$ and with $K$, the bounds for $I,F,J$ and $I,F,K$ in \S\ref{sec:three}, Proposition~\ref{prop:IFJK} and the hypothesis of Theorem~\ref{thm:five5}.

\begin{lemma}[Unbiased pairs]\label{lem:mu}
For every $\theta$: $I$ is unbiased with each of $F,H,J,K$, and $F$ is unbiased with $H$. The overlaps of $F$ and $J$ are
\begin{equation}\label{tab:FJ}
\bigl(|\braket{f_i}{j_k}|^2\bigr)_{i,k}=\frac14\begin{pmatrix}
1&1&1&1\\
1&1&1&1\\
1-\cos x\sin r&1+\cos x\sin r&1+\cos x\sin s&1-\cos x\sin s\\
1+\cos x\sin r&1-\cos x\sin r&1-\cos x\sin s&1+\cos x\sin s
\end{pmatrix},
\end{equation}
and those of $F$ and $K$ are obtained by replacing $(r,s)$ with $(t,u)$ and exchanging the last two rows. Let
\begin{equation}\label{eq:kappa}
 \kappa_J=|\cos x|\max(|\sin r|,|\sin s|),\qquad \kappa_K=|\cos x|\max(|\sin t|,|\sin u|).
\end{equation}
The largest squared overlap of $F$ and $J$ is $\frac{1+\kappa_J}4$, and that of $F$ and $K$ is $\frac{1+\kappa_K}4$. So $F$ and $J$ are unbiased iff $\kappa_J=0$, and $F$ and $K$ iff $\kappa_K=0$.
\end{lemma}
\begin{proof}
All entries of $F,H,J,K$ have modulus $\frac12$. A direct computation gives
$2F^\dagger H=\left(\begin{smallmatrix}1&1&E_z&-E_z\\1&1&-E_z&E_z\\ \iu\bar E_xE_y&-\iu\bar E_xE_y&1&1\\ -\iu\bar E_xE_y&\iu\bar E_xE_y&1&1\end{smallmatrix}\right)$.
For \eqref{tab:FJ}, for instance $4\braket{f_2}{j_0}=(1+\iu\bar E_x)-E_r(1-\iu\bar E_x)$, and since $(1+\iu\bar E_x)(1+\iu E_x)=2\iu\cos x$ its squared modulus is $4-4\cos x\sin r$; the other entries are similar, and $K$ follows from the symmetry $J\leftrightarrow K$.
\end{proof}
Two edge bases $M,M'$ are unbiased iff their four angles lie in $\frac\pi2+\pi\Z$: a column of $M$ and a column of $M'$ lie on edges meeting at one vertex $\nu$, and by Lemma~\ref{lem:edge}(1) their overlap is a product of $|\cos\frac\alpha2|$ or $|\sin\frac\alpha2|$ with $\alpha=\alpha_M(\nu)$ and the same with $\alpha=\alpha_{M'}(\nu)$.

The pairing lemma below is the basic device for lower bounds: it is used in Theorem~\ref{thm:edge3}, in Proposition~\ref{thm:IFHM} and, for five bases, in Theorem~\ref{thm:five4}.

\begin{lemma}[Pairing]\label{lem:pair}
Let $T$ contain $n$ disjoint pairs of bases that are unbiased for the given $\theta$. Then $\Sigma_T\ge2n$, and if $\Sigma_T(\psi)=2n$, every basis of $T$ outside these pairs has entropy $0$ at $\psi$, i.e.\ $\psi$ is one of its columns.
If two edge bases have entropy $0$ at $\psi$, then $\psi$ is a vertex $v_\nu$ and the edges of these two bases at $\nu$ are closed.
\end{lemma}
\begin{proof}
Lemma~\ref{lem:MU} on each pair and $h\ge0$ on the rest; the second part is Lemma~\ref{lem:edge}(2).
\end{proof}

\section{Three bases}\label{sec:three}

There are ten triples. At the MUB point each is a triple of MUBs, hence equivalent to a triple $\{I,F,H\}$ \cite{BWB10}, and has $q_T=3$ by Theorem~\ref{thm:IFH}.
Away from it they fall into four groups. $I,F,H$ stay pairwise unbiased, and $q_{IFH}=3$ for every $\theta$. A triple with two edge bases has $q_T\ge2$, from an unbiased pair or, for $FJK$, from a comparison with the vertex basis; the value $2$ is reached at a vertex that is a column of both edge bases and, for $FJK$, in one further case (Theorem~\ref{thm:edge3}). The triple $H,J,K$ drops to $0$ at a closed star (Proposition~\ref{cor:HJK}).
In $IFJ$ and $IFK$ the pair $F,J$ (or $F,K$) is in general not unbiased, and only a weaker bound is proved.

\begin{theorem}[The triple $I,F,H$]\label{thm:IFH}
For every $\theta$, $q_{IFH}(\theta)=3$, and $\Sigma_{IFH}(\psi)=3$ iff each of the three distributions is $(\frac12,\frac12,0,0)$ up to order. The minimisers are, up to a phase:
(a) for every $\theta$, the four states $(v_{\mathrm A}\pm v_{\mathrm D})/\sqrt2$, $(v_{\mathrm B}\pm v_{\mathrm C})/\sqrt2$ on the $H$-edges, i.e.\ $(e_0\pm e_1)/\sqrt2$ and $(e_2\pm e_3)/\sqrt2$;
(b) in addition, iff $x\in\frac\pi2+\pi\Z$ and $y,z\in\pi\Z$, the eight states $(v_P\pm v_Q)/\sqrt2$ on the edges of $J$ and $K$.
\end{theorem}
\begin{proof}
\emph{Equality.} Since $I,F,H$ are pairwise unbiased for every $\theta$ (Lemma~\ref{lem:mu}), Lemma~\ref{lem:coll} gives $\Sigma_{IFH}\ge3$.
If $\Sigma_{IFH}=3$, every inequality in its proof is an equality: the three $P_B$ are equal (strict convexity of $-\log$), their mean is $\frac12$, and each distribution is constant on its support.
A distribution constant on $m$ points has $P=\frac1m$, so $m=2$. The converse is clear.

\emph{Minimisers.} Since $p^I$ is uniform on two outcomes $\{i,j\}$, $\psi=(e_i+we_j)/\sqrt2$ with $|w|=1$, up to a phase. For $B\in\{F,H\}$ write the entries as $\beta_{mk}/2$ with $|\beta_{mk}|=1$ and
$\varrho_k=\beta_{jk}/\beta_{ik}$. Then
\[
 p^B_k=\frac{|\bar\beta_{ik}+w\bar\beta_{jk}|^2}{8}=\frac{1+\mathrm{Re}(w/\varrho_k)}{4},
\]
which lies in $\{0,\frac12\}$ iff $w=\pm\varrho_k$. So $\psi$ is a minimiser iff all four ratios $\varrho_k$ of $F$ and all four of $H$ lie in $\{w,-w\}$.
For $\{i,j\}=\{0,1\}$ the ratios are $(1,1,-1,-1)$ for both $F$ and $H$; for $\{i,j\}=\{2,3\}$ they are $(1,1,-1,-1)$ for $F$ and $(-1,-1,1,1)$ for $H$. Hence $w=\pm1$ works for every $\theta$;
by the expressions of $e_k$ in \S\ref{sec:vertex}, $(e_0+e_1)/\sqrt2=(v_{\mathrm B}+v_{\mathrm C})/\sqrt2$, $(e_0-e_1)/\sqrt2=(v_{\mathrm A}+v_{\mathrm D})/\sqrt2$, and similarly for $e_2\pm e_3$. This is (a).
For $i\in\{0,1\}$, $j\in\{2,3\}$, the ratios of $F$ are $\pm1$ (both signs occur) and $\pm\iu E_x$, so one needs $w=\pm1$ and $\iu E_x$ real, i.e.\ $x\in\frac\pi2+\pi\Z$; the ratios of $H$ are $\pm E_y,\pm E_z$, real iff $y,z\in\pi\Z$.
The resulting eight states $(e_i\pm e_j)/\sqrt2$ are the states $(v_P\pm v_Q)/\sqrt2$ on $\mathrm{AB},\mathrm{CD},\mathrm{AC},\mathrm{BD}$ (for instance $v_{\mathrm A}+v_{\mathrm B}=e_0-e_2$). This is (b).
\end{proof}

\begin{theorem}[Triples with two edge bases]\label{thm:edge3}
Let $T\in\{IHJ,IHK,IJK,FHJ,FHK,FJK\}$ and let $M_1,M_2$ be the edge bases in $T$. For every $\theta$, $q_T(\theta)\ge 2$, and $q_T(\theta)=2$ iff
(i) some vertex $\nu$ has $\alpha_{M_1}(\nu),\alpha_{M_2}(\nu)\in\pi\Z$, or (ii) $T=FJK$, $x\in\pi\Z$ and $r,s,t,u\in\frac\pi2+\pi\Z$.
The minimisers are the vertices in (i) and $f_2,f_3$ in (ii).
\end{theorem}
\begin{proof}
\emph{Lower bound.} If $I\in T$, or $T\in\{FHJ,FHK\}$, use Lemma~\ref{lem:pair} with the pair $(I,M_1)$ or $(F,H)$.
For $FJK$, each column of $J$ lies in one of the blocks $\mathrm{span}(v_{\mathrm A},v_{\mathrm B})$, $\mathrm{span}(v_{\mathrm C},v_{\mathrm D})$ (Lemma~\ref{lem:edge}), and each column of $K$ in $\mathrm{span}(v_{\mathrm A},v_{\mathrm C})$ or $\mathrm{span}(v_{\mathrm B},v_{\mathrm D})$.
Let $\lambda=p_{\mathrm A}+p_{\mathrm B}$ and $\mu=p_{\mathrm A}+p_{\mathrm C}$ be the weights of the $J$-block $\mathrm{span}(v_{\mathrm A},v_{\mathrm B})$ and of the $K$-block $\mathrm{span}(v_{\mathrm A},v_{\mathrm C})$, where $p_X=|\braket{v_X}\psi|^2$.
Grouping the outcomes of $J$ by block gives $h_J\ge\hb(\lambda)$, with equality iff on each block of positive weight the normalised projection of $\psi$ is a column of $J$; similarly $h_K\ge\hb(\mu)$.
A vertex is determined by its $J$-block and its $K$-block, so $h_V\le\hb(\lambda)+\hb(\mu)$, with equality iff $p_{\mathrm A}p_{\mathrm D}=p_{\mathrm B}p_{\mathrm C}$.
Hence $\Sigma_{FJK}\ge h_F+\hb(\lambda)+\hb(\mu)\ge h_F+h_V\ge2$, since $F$ and $V$ are unbiased.

\emph{Vertices.} By \eqref{eq:vertexcost}, $\Sigma_T(v_\nu)=2$ iff $\alpha_{M_1}(\nu),\alpha_{M_2}(\nu)\in\pi\Z$. It remains to show that no other state reaches $2$, except in case (ii).

\emph{$IJK$, $IHJ$, $IHK$.} The groupings $[h_I+h_{M_1}]+h_{M_2}$ and $[h_I+h_{M_2}]+h_{M_1}$ and Lemma~\ref{lem:pair} show that $\psi$ is the common vertex.

\emph{$FHJ$ ($FHK$ is identical).} $\Sigma=2$ forces $h_J=0$ and $h_F+h_H=2$, so $\psi$ is a column of $J$. If it is not a vertex, $\psi=c_Pv_P+c_Qv_Q$ on $\mathrm{AB}$ or $\mathrm{CD}$ with $p=|c_P|^2\in(0,1)$ and $c_Q/c_P$ imaginary.
The two vertices lie on different edges of $H$, so grouping $p^H$ by these edges gives $h_H\ge\hb(p)$, and Lemma~\ref{lem:Fedge} gives $h_F+h_H>2$.

\emph{$FJK$.} Equality in the chain above forces: (a) for each block of $J$ with positive probability, the normalised projection of $\psi$ on it is a column of $J$; (b) the same for $K$;
(c) $p_{\mathrm A}p_{\mathrm D}=p_{\mathrm B}p_{\mathrm C}$; (d) $h_F+h_V=2$. By (c) the support of $p^V$ is a product set, with $1$, $2$ or $4$ elements.
\begin{itemize}
\item One element: $\psi$ is a vertex.
\item Two elements $\{P,Q\}$: by (c) $PQ$ is an edge of $J$ or $K$, say $J$;
by (a) $\psi$ is a column of $J$ that is not a vertex, so its coordinates have imaginary ratio, and $h_V=\hb(p)$; Lemma~\ref{lem:Fedge} contradicts (d).
\item Four elements: this case is Lemma~\ref{lem:FJK4} (Appendix~\ref{app:lemmas}).
\end{itemize}
Conversely, at $x\in\pi\Z$ and $r,s,t,u\in\frac\pi2+\pi\Z$, $\{f_2,f_3\}=\{\frac12(v_{\mathrm A}\mp\iu v_{\mathrm B}\pm\iu v_{\mathrm C}+v_{\mathrm D})\}$ (Table~\ref{tab:V}) and $h_F=0$. The projections of $f_2,f_3$ on the edges $\mathrm{AB},\mathrm{CD}$ (resp.\ $\mathrm{AC},\mathrm{BD}$) are multiples of $(v_P\pm\iu v_Q)/\sqrt2$, which are columns of $J$ (resp.\ $K$) because these edges are balanced. Hence $p^J$ and $p^K$ are $(\frac12,\frac12,0,0)$ up to order, and $\Sigma_{FJK}=0+1+1=2$.
\end{proof}

\begin{proposition}[The triple $H,J,K$]\label{cor:HJK}
$q_{HJK}(\theta)=0$ iff some vertex has its whole star closed, and then the minimisers are these vertices.
\end{proposition}
\begin{proof}
$\Sigma_{HJK}(\psi)=0$ iff $\psi$ is a common column of $H,J,K$; by Lemma~\ref{lem:edge}(2) it is then a vertex, and a vertex is a column of all three iff its star is closed.
\end{proof}

\paragraph{The triples $I,F,J$ and $I,F,K$.} Lemma~\ref{lem:MU} on the three pairs and Lemma~\ref{lem:mu} give $q_{IFJ}\ge3-\frac12\log(1+\kappa_J)\ge\frac52$, and the same for $IFK$ with $\kappa_K$ (the numbers $\kappa_J,\kappa_K$ are defined in \eqref{eq:kappa}).
Numerically the minimum stays $\ge3$ (\S\ref{sec:numother}).

\section{Four bases}\label{sec:four}

There are five quadruples. At the MUB point every quadruple consists of four MUBs; numerically $q_T=5$ for each (\S\ref{sec:numother}), the value found in \cite{RMM17}.
Each quadruple contains two disjoint pairs. When both pairs are unbiased, as in $IFHJ$ and $IFHK$, Lemma~\ref{lem:pair} gives $4$; when only one is, as in $IHJK$ and $FHJK$, the bound comes from \S\ref{sec:three} and is $2$; $IFJK$ lies in between.
Apart from Proposition~\ref{prop:open4}, the results follow from Lemma~\ref{lem:pair}, the vertex entropies \eqref{eq:vertexcost} and \S\ref{sec:three}.

\begin{proposition}[Quadruples containing $I,F,H$]\label{thm:IFHM}
For $M\in\{J,K\}$ and every $\theta$, $q_{IFHM}(\theta)\ge 4$, and
\[
 q_{IFHM}(\theta)\le4+\min\Bigl\{\tfrac12\textstyle\sum_{e\in M}\gb(\alpha_e),\ \tfrac12\bigl[\gb(y)+\gb(z)+\hb\bigl(\tfrac{1+\sin x}2\bigr)\bigr],\ \min_\nu\bigl(\gb(\alpha_H(\nu))+\gb(\alpha_M(\nu))\bigr)\Bigr\}.
\]
Hence $q_{IFHM}(\theta)=4$ if (i) both $M$-edges are closed, (ii) $x\in\frac\pi2+\pi\Z$ and $y,z\in\pi\Z$, or (iii) some vertex has its $H$-edge and its $M$-edge closed.
\end{proposition}
\begin{proof}
$\Sigma_{IFHM}=[h_I+h_M]+[h_F+h_H]\ge 4$ by Lemma~\ref{lem:pair}. The three upper bounds are values at explicit states.
At $(v_{\mathrm A}+v_{\mathrm D})/\sqrt2$, Lemma~\ref{lem:mid} gives $h_I=h_F=h_H=1$, and $\mathrm A,\mathrm D$ lie on different $M$-edges.
At $(v_P+v_Q)/\sqrt2$ on an edge of $M$, it gives $h_I=h_M=1$, $h_F=1+\frac12\hb(\frac{1+\sin x}2)$, and $h_H=1+\frac12[\gb(y)+\gb(z)]$, since $P,Q$ lie on different $H$-edges. The last bound is \eqref{eq:vertexcost}.
\end{proof}
Numerically $q_{IFHM}>4$ outside (i)--(iii) (\S\ref{sec:numother}); whether (i)--(iii) are also necessary is open.

\begin{proposition}[The quadruple $I,F,J,K$]\label{prop:IFJK}
$q_{IFJK}(\theta)\ge4-\log\bigl(1+\min(\kappa_J,\kappa_K)\bigr)\ge3$, with $\kappa_J,\kappa_K$ as in \eqref{eq:kappa}. In particular $q_{IFJK}\ge4$ if $F$ is unbiased with $J$ or with $K$, i.e.\ if $\min(\kappa_J,\kappa_K)=0$. In that case $q_{IFJK}=4$ if (i) some vertex has its $J$-edge and its $K$-edge closed, or (ii) $x\in\frac\pi2+\pi\Z$ and both edges of $J$ or both edges of $K$ are closed.
\end{proposition}
\begin{proof}
$\Sigma_{IFJK}=[h_I+h_K]+[h_F+h_J]\ge2+2-\log(1+\kappa_J)$ by Lemma~\ref{lem:MU} and \eqref{tab:FJ}, \eqref{eq:kappa}; exchange $J$ and $K$.
In (i), $\Sigma_{IFJK}(v_\nu)=4+\gb(\alpha_J(\nu))+\gb(\alpha_K(\nu))=4$ by \eqref{eq:vertexcost}. In (ii) with $t,u\in\pi\Z$, $(v_{\mathrm A}+v_{\mathrm B})/\sqrt2$ has $h_I=h_J=h_F=1$ and $h_K=1+\frac12(\gb(t)+\gb(u))=1$ (Lemma~\ref{lem:mid}); exchange $J$ and $K$.
\end{proof}
For $x\notin\frac\pi2+\pi\Z$, $\min(\kappa_J,\kappa_K)=0$ means $r,s\in\pi\Z$ or $t,u\in\pi\Z$, and (i) then asks for one more closed edge in the other matching; for $x\in\frac\pi2+\pi\Z$, (i) asks for a closed $J$-edge and a closed $K$-edge with a common vertex.

\begin{conjecture}\label{conj:IFJK}
$q_{IFJK}(\theta)\ge4$ for every $\theta$.
\end{conjecture}

\paragraph{Why we expect $q_{IFJK}\ge4$.} Proposition~\ref{prop:IFJK} gives $4-\log(1+\min(\kappa_J,\kappa_K))$, which falls to $3$ at $x\in\pi\Z$ when $r,s,t,u\in\frac\pi2+\pi\Z$ (all four edges balanced, $\kappa_J=\kappa_K=1$ in \eqref{eq:kappa}): then $F$ is as far from unbiased with $J$ and with $K$ as possible, and the pair $(F,J)$ gives only $1$ instead of $2$. The gap between this bound and the conjectured value $4$ is a gap of the method, not an observed phenomenon. We have found no parameter at which $q_{IFJK}<4$ (\S\ref{sec:numifjk} and \S\ref{sec:numscan}, Figure~\ref{fig:ifjk}): in the critical regime $r=s=t=u=\frac\pi2$ the numerical minimum $q_{IFJK}(x)$ equals $4$ at $x=0$ and $x=\pi$, where the pairwise bound is $3$, and rises to $5$ at $x=\frac\pi2$; and a scan over classes of parameters, over random values of $\theta$, and a joint minimisation of $\Sigma_{IFJK}$ over $(\theta,\psi)$ from many random starts, found no value below $4$.
Moreover, in the critical regime the states $\psi_b=\frac12(v_{\mathrm A}+\iu E_bv_{\mathrm B}-\iu E_bv_{\mathrm C}+v_{\mathrm D})$ of Proposition~\ref{prop:xline} have $\Sigma_{IFJK}(\psi_b)=4+\gb(x-b)+2\gb(b)\ge4$, with equality at $x=0$, $b=0$, and the numerical minimum coincides with $\bar q(x)-2$ (\S\ref{sec:numifjk}), where $\bar q(x)=6+\min_b[\gb(x-b)+2\gb(b)]$ is the upper bound of Proposition~\ref{prop:xline}; so the curve of the numerical minimum touches the conjectured threshold exactly where the pairwise bound is lowest.

\begin{corollary}[Quadruples with three edge bases]\label{cor:HJK4}
For $T\in\{IHJK,FHJK\}$ and every $\theta$, $q_T(\theta)\ge 2$, and $q_T(\theta)=2$ iff some vertex has its whole star closed; the minimisers are these vertices.
\end{corollary}
\begin{proof}
$\Sigma_{IHJK}=\Sigma_{IJK}+h_H$ and $\Sigma_{FHJK}=\Sigma_{FHJ}+h_K$. By Theorem~\ref{thm:edge3} the value $2$ is attained only at a vertex with the two relevant edges closed, and the remaining entropy vanishes there iff the third edge is closed.
\end{proof}

\subsection{One balanced matching: the two-qubit frame}\label{sec:frame}

If both edges of one matching are balanced, no star is closed and Corollary~\ref{cor:HJK4} gives only $q_{IHJK}>2$.
Labelling the vertices by two bits makes $I$, and such a matching, product bases of Pauli eigenvectors (Lemma~\ref{lem:frame}). This gives $q_{IHJK}\ge3$ (Proposition~\ref{prop:open4}), the starting point for five bases in Theorem~\ref{thm:five5}.

\paragraph{Why mixed states appear here.} The optimisation is over pure states $\psi\in\C^4$, but Lemma~\ref{lem:frame} identifies $\C^4\simeq\C^2_P\otimes\C^2_Q$, and a pure state that is entangled across the two qubits has \emph{mixed} reduced states $\rho_P=\mathrm{Tr}_Q\ket\psi\!\bra\psi$ and $\rho_Q=\mathrm{Tr}_P\ket\psi\!\bra\psi$, with $S(\rho_P)=S(\rho_Q)=\Ent>0$ (see also Remark~\ref{rem:mixed}).
This is why the inequalities below are needed for mixed qubit states. The Holevo bound (Lemma~\ref{lem:holevo}) costs $-\Ent$ in each of the two steps (a), (b) of the proof of Proposition~\ref{prop:open4}, and the Pauli inequalities for mixed states (Lemma~\ref{lem:pauli}) give back $+S(\rho_Q)$ and $+S(\rho_P)$, that is $+2\Ent$, which cancels the $-2\Ent$ of the Holevo steps.

\begin{lemma}[Holevo bound \cite{Hol73} and its equality case]\label{lem:holevo}
Let $\{p_k,\rho_k\}$ be an ensemble of states with average $\bar\rho=\sum_kp_k\rho_k$, let $W$ be the index ($W=k$ with probability $p_k$), and let $Y$ be the outcome of measuring $\rho_W$ in an orthonormal basis $\mathcal B$.
Then $I(W;Y)\le\chi:=S(\bar\rho)-\sum_kp_kS(\rho_k)$, with $I$ as in \eqref{eq:MIrel}.
If $\rho_0,\rho_1$ are two distinct pure qubit states with $p_0,p_1>0$ and equality holds, then $\rho_0,\rho_1$ are the two vectors of $\mathcal B$.
\end{lemma}
Holevo \cite{Hol73} stated that the inequality is strict if the $\rho_k$ do not all commute (see also \cite{HJPW04}); for completeness we prove the case used below.
\begin{proof}[Proof of the equality case]
Let $\mathcal M$ be the measurement channel and $D$ the relative entropy. Then $\chi=\sum_kp_kD(\rho_k\|\bar\rho)$ and $I(W;Y)=\sum_kp_kD(\mathcal M\rho_k\|\mathcal M\bar\rho)$; each term decreases under $\mathcal M$, so equality holds termwise.
By Petz's theorem \cite{Pet86,Pet88} (see also \cite{HJPW04}, Thm.~3), $D(\mathcal M\rho_k\|\mathcal M\bar\rho)=D(\rho_k\|\bar\rho)$ implies $\mathcal R(\mathcal M\rho_k)=\rho_k$ for the explicit recovery map
$\mathcal R(Z)=\bar\rho^{1/2}\mathcal M^\dagger\bigl((\mathcal M\bar\rho)^{-1/2}Z(\mathcal M\bar\rho)^{-1/2}\bigr)\bar\rho^{1/2}$, which depends only on $\bar\rho$ and $\mathcal M$. Here $\bar\rho$ has rank two, since $\rho_0\ne\rho_1$ are pure and $p_0,p_1>0$, so the diagonal matrix $\mathcal M\bar\rho$ is positive definite and $(\mathcal M\bar\rho)^{-1/2}$ exists. So the same $\mathcal R$ recovers $\rho_0$ and $\rho_1$.
Since $\mathcal M\rho_k=\sum_jp(j|k)\ket j\!\bra j$, $\rho_k=\sum_jp(j|k)\,\omega_j$ with $\omega_j=\mathcal R(\ket j\!\bra j)$. A pure state is not a nontrivial mixture, so $\omega_j=\rho_k$ whenever $p(j|k)>0$.
As $\rho_0\neq\rho_1$, the supports of $p(\cdot|0)$ and $p(\cdot|1)$ are disjoint; with two outcomes each $\rho_k$ gives a deterministic outcome, i.e.\ is a vector of $\mathcal B$.
\end{proof}

For a qubit state $\varrho$ with Bloch vector $n$, measuring the Pauli operator $\sigma_k$, $k\in\{x,y,z\}$, gives outcome probabilities $\frac{1\pm n_k}2$; we write $\Hs(\sigma_k)$ for the entropy of this outcome.
Thus, by \eqref{eq:phi}, $\Hs(\sigma_k)=1-\varphi(\sqrt{n_k^2})$ and $S(\varrho)=1-\varphi(\sqrt{|n|^2})$, and $t\mapsto1-\varphi(\sqrt t)$ is strictly concave by Lemma~\ref{lem:series}(iii).

We next prove Lemma~\ref{lem:pauli}, the Pauli inequalities for mixed qubit states with their equality cases. It supplies steps (d) and (e) of the proof of Proposition~\ref{prop:open4}, which cancel the loss of the Holevo bound, and it is reused for the equality cases of Theorem~\ref{thm:five5}.

\begin{lemma}[Pauli triple and Pauli pair]\label{lem:pauli}
For every qubit state, $\Hs(\sigma_x)+\Hs(\sigma_y)+\Hs(\sigma_z)\ge2+S(\varrho)$, with equality iff $n$ is parallel to a coordinate axis or $n=0$; and $\Hs(\sigma_x)+\Hs(\sigma_z)\ge1+S(\varrho)$, with equality iff $n$ is parallel to the $x$ or the $z$ axis, or $n=0$.
\end{lemma}
The inequalities are known (the first for pure states is \cite{SR95}, the second is Corollary~\ref{cor:berta} with $d=2$); we need the equality cases.
\begin{proof}
The point $(n_x^2,n_y^2,n_z^2)$ lies in the simplex $\{t_k\ge0,\ \sum t_k=|n|^2\}$, and $\sum_k[1-\varphi(\sqrt{t_k})]$ is strictly concave, so its minimum is attained only at the vertices, where it equals $S(\varrho)+2$.
For the pair, $(n_x^2,n_z^2)$ lies in the triangle $\{t_x,t_z\ge0,\ t_x+t_z\le|n|^2\}$, whose vertices give $2$, $1+S(\varrho)$, $1+S(\varrho)$; the value $2$ exceeds $1+S(\varrho)$ unless $n=0$.
\end{proof}

Lemma~\ref{lem:frame} puts $I$, a balanced matching and a second matching in the form of Pauli measurements on two qubits. It is the setting of Proposition~\ref{prop:open4} and of the case analysis (product and entangled states) in the proof of Theorem~\ref{thm:five5}.

\begin{lemma}[Two-qubit frame]\label{lem:frame}
Let $M_1,M_2$ be two different matchings and $M_3$ the third. Label each vertex by $(P,Q)\in\{0,1\}^2$, where $P$ indexes the $M_1$-edge and $Q$ the $M_2$-edge containing it, and identify $v_{PQ}$ with $\ket P\otimes\ket Q$. Then:
(1) the basis $I$ is the product basis of $\sigma_x\otimes\sigma_x$ eigenvectors (up to signs of its vectors);
(2) every column of $M_2$ lies in one of the subspaces $\{Q=\mathrm{const}\}$, so the outcome of $M_2$ determines the outcome of $\sigma_z$ on $Q$; within that subspace the column is a qubit state on $P$ with Bloch vector in the $yz$ plane;
(3) if both edges of $M_1$ are balanced, $M_1$ is the product basis of $\sigma_z\otimes\sigma_y$ eigenvectors.
The statements do not depend on how the edges are labelled $0,1$.
\end{lemma}
\begin{proof}
(1) In the frame the edges of $M_1$, $M_2$, $M_3$ are $\{P=\mathrm{const}\}$, $\{Q=\mathrm{const}\}$ and $\{P+Q=\mathrm{const}\}$, so by the expressions of $e_k$ in \S\ref{sec:vertex}
the four vectors are $\pm\frac12(-1)^{aP+bQ}$, $(a,b)\in\{0,1\}^2$. Relabelling an edge changes only signs.
(2) By Lemma~\ref{lem:edge}(1) a column of $M_2$ lies on one edge of $M_2$, with an imaginary ratio of coordinates; such a qubit state has $n_x=2\,\mathrm{Re}(\bar c_0c_1)=0$.
(3) For a balanced edge the two columns are $(v_{P0}\pm\iu v_{P1})/\sqrt2=\ket P\otimes\frac{\ket0\pm\iu\ket1}{\sqrt2}$.
\end{proof}

\paragraph{Example: a Bell state in the frame.} Take $(M_1,M_2)=(H,J)$, so that $P$ indexes the edges $\{\mathrm{AD},\mathrm{BC}\}$ of $H$ and $Q$ the edges $\{\mathrm{AB},\mathrm{CD}\}$ of $J$:
\[
 \mathrm A=(0,0),\qquad \mathrm D=(0,1),\qquad \mathrm B=(1,0),\qquad \mathrm C=(1,1).
\]
The state $\psi=(v_{\mathrm A}+v_{\mathrm C})/\sqrt2=(\ket{00}+\ket{11})/\sqrt2$ is maximally entangled: $\rho_P=\rho_Q=\frac12\mathbf 1_2$ and $\Ent=1$. In the proof of Proposition~\ref{prop:open4} below, the two Holevo steps (a), (b) lose $\Ent=1$ each. The Pauli inequalities (d), (e) hold with equality, since all Pauli entropies equal $1$: $\Hs(\sX_Q)+\Hs(\sY_Q)+\Hs(\sZ_Q)=3=2+\Ent$ and $\Hs(\sX_P)+\Hs(\sZ_P)=2=1+\Ent$. They gain $+\Ent$ each, so the two losses are exactly cancelled and the sum of (a)--(e) is $2+3-2=3$.

Proposition~\ref{prop:open4} combines Lemmas~\ref{lem:holevo}, \ref{lem:pauli} and~\ref{lem:frame} into a bound on three entropies. We state it for four bases, where it gives $q_{IHJK}\ge3$, and its inequalities (a)--(e) are the core of the bound $q\ge5$ for five bases in Theorem~\ref{thm:five5}.

\begin{proposition}[One balanced matching]\label{prop:open4}
If both edges of a matching $M_1$ are balanced, then $\Sigma_{I M_1M_2}\ge 3$ for each other matching $M_2$, with equality at every vertex whose $M_2$-edge is closed. In particular $q_{IHJK}\ge 3$ in that case.
\end{proposition}
\begin{proof}
Use the frame of Lemma~\ref{lem:frame} for $(M_1,M_2)$: there $I$ is the $\sigma_x\otimes\sigma_x$ basis, $M_1$ the $\sigma_z\otimes\sigma_y$ basis, and the outcome of $M_2$ determines that of $\sigma_z$ on $Q$.
Write $\psi=\sum_{P,Q}C_{PQ}\ket P\ket Q$ and let $\Ent=S(\rho_P)=S(\rho_Q)$ be the entanglement entropy of $\psi$, with $\rho_P,\rho_Q$ the reduced states.
Let $\sX_P,\sZ_P$ be the outcomes of $\sigma_x,\sigma_z$ on $P$ and $\sX_Q,\sY_Q,\sZ_Q$ those on $Q$. Measuring $\sigma_x$ on $P$ leaves $Q$ in pure conditional states with average $\rho_Q$, so Lemma~\ref{lem:holevo} gives $I(\sX_P;\sX_Q)\le\Ent$, i.e.
\[
 \text{(a)}\quad h_I=\Hs(\sX_P\sX_Q)\ge \Hs(\sX_P)+\Hs(\sX_Q)-\Ent,\qquad \text{(b)}\quad h_{M_1}=\Hs(\sZ_P\sY_Q)\ge \Hs(\sZ_P)+\Hs(\sY_Q)-\Ent,
\]
the second in the same way. By Lemma~\ref{lem:frame}(2), grouping the outcomes of $M_2$ by the value of $\sZ_Q$, (c) $h_{M_2}=\Hs(\sZ_Q)+\sum_bp_b\,\Hs(M_2\mid\sZ_Q=b)\ge \Hs(\sZ_Q)$.
Lemma~\ref{lem:pauli} gives (d) $\Hs(\sX_Q)+\Hs(\sY_Q)+\Hs(\sZ_Q)\ge2+\Ent$ and (e) $\Hs(\sX_P)+\Hs(\sZ_P)\ge1+\Ent$. Summing (a)--(e) gives $3$.
At a vertex with closed $M_2$-edge, \eqref{eq:vertexcost} gives $2+1+0$.
\end{proof}

\section{Five bases}\label{sec:five}

Two disjoint unbiased pairs give $q\ge4$, and the vertices give the upper bound $U^\ast$ defined in Theorem~\ref{thm:five4}. \S\ref{sec:five-four} shows that $q=4$ exactly where $U^\ast=4$ and estimates $q$ near this set.
\S\ref{sec:five-skel} proves $q=U^\ast$ at part of the points where every edge is closed or balanced, and \S\ref{sec:five-xline} treats a line through $\theta_{\mathrm{MUB}}$, where all edges are balanced.

\subsection{\texorpdfstring{The value $4$}{The value 4}}\label{sec:five-four}

\begin{theorem}[The value $4$]\label{thm:five4}
For every $\theta\in\R^7$,
\[
 4\le q(\theta)\le U^\ast(\theta):=4+\min_{\nu}\sum_{e\in\mathrm{star}(\nu)}\gb(\alpha_e)\ \le 7 .
\]
Here $\gb$ is the edge function \eqref{eq:gdef}. Moreover $q(\theta)=4$ iff $U^\ast(\theta)=4$, i.e.\ iff the star of some vertex is closed:
\[
 (\mathrm A)\ r,t,z\in\pi\Z,\qquad (\mathrm B)\ r,u,y\in\pi\Z,\qquad (\mathrm C)\ s,t,y\in\pi\Z,\qquad (\mathrm D)\ s,u,z\in\pi\Z ;
\]
the minimisers are then these vertices. In $(\R/\pi\Z)^7$ the set $\{q=4\}$ is the union of four $4$-dimensional tori.
\end{theorem}
\begin{proof}
$\Sigma=[h_I+h_J]+[h_F+h_H]+h_K$ and $\Sigma=[h_I+h_K]+[h_F+h_H]+h_J$. By Lemma~\ref{lem:pair}, $\Sigma\ge4$, and $\Sigma(\psi)=4$ forces $h_J=h_K=0$, so $\psi=v_\nu$ with closed $J$- and $K$-edges;
then $h_F(v_\nu)=2$ forces $h_H(v_\nu)=0$, i.e.\ the $H$-edge is closed. The upper bound is $\Sigma(v_\nu)$, by \eqref{eq:vertexcost}.
\end{proof}
Near the four tori, $q-4$ is bounded below in terms of the distance of the $J$- and $K$-angles from $\pi\Z$:

\begin{theorem}[Stability in the $J,K$ directions]\label{thm:stab}
Let $d_{JK}(\theta)=\min_{j\in\{r,s\},k\in\{t,u\}}\max(\dpi j,\dpi k)$, the minimum over the four pairs formed by a $J$-edge and a $K$-edge. Then $q(\theta)\ge 4+\gb(d_{JK}(\theta)/2)$.
\end{theorem}
\begin{proof}
Let $\varepsilon=\Sigma(\psi)-4\ge0$. If $\varepsilon\ge1$ there is nothing to prove, since $\gb\le1$; assume $\varepsilon<1$.

\emph{Step 1.} The two groupings in the proof of Theorem~\ref{thm:five4} give $h_K\le\varepsilon$ and $h_J\le\varepsilon$.

\emph{Step 2.} If a distribution $p$ on four outcomes has maximum $1-\delta\ge\frac12$, then $\Hs(p)\ge\hb(\delta)$, since $(1-\delta,\delta,0,0)$ majorises $p$ and $\Hs$ is Schur-concave.
If the maximum is $\le\frac12$ then $\Hs(p)\ge1$. Since $h_J,h_K<1$, the largest weights of $p^J$ and $p^K$ are $1-\delta_J,1-\delta_K$ with $\delta_J,\delta_K<\frac12$, and $\hb(\delta_J),\hb(\delta_K)\le\varepsilon$.
Put $\delta=\max(\delta_J,\delta_K)$, so $\hb(\delta)\le\varepsilon$.

\emph{Step 3.} Let $\ket{j_a},\ket{k_b}$ be the columns of largest weight. In the Fubini--Study distance $d(\phi,\chi)=\arccos|\braket\phi\chi|$, a metric on rays, $d(\psi,j_a)=\arcsin\sqrt{\delta_J}$ and $d(\psi,k_b)=\arcsin\sqrt{\delta_K}$, both $<\frac\pi4$.
By the triangle inequality $|\braket{j_a}{k_b}|\ge\cos\beta$ with $\beta=2\arcsin\sqrt\delta<\frac\pi2$.

\emph{Step 4.} The columns $j_a,k_b$ lie on an edge of $J$ and an edge of $K$, which share one vertex $\nu$, and $|\braket{j_a}{k_b}|=|\braket{j_a}{v_\nu}|\,|\braket{v_\nu}{k_b}|$.
By Lemma~\ref{lem:edge}(1) the first factor is $|\cos\frac\alpha2|$ or $|\sin\frac\alpha2|$ with $\alpha=\alpha_J(\nu)$, and the second is the same with $\alpha=\alpha_K(\nu)$.
Their product is $\ge\cos\beta$ and each is $\le1$, so each is $\ge\cos\beta$; for both angles this puts $\frac\alpha2$ within $\beta$ of $\frac\pi2\Z$, i.e.\ $\dpi\alpha\le2\beta$. Hence $d_{JK}(\theta)\le2\beta=4\arcsin\sqrt\delta$.

\emph{Step 5.} So $\delta\ge\sin^2\frac{d_{JK}}4$; both numbers lie in $[0,\frac12)$ and $\hb$ increases there, so $\varepsilon\ge\hb(\delta)\ge\hb(\sin^2\frac{d_{JK}}4)=\gb(\frac{d_{JK}}2)$.
\end{proof}

For a vertex $\nu$ whose $H$-edge is closed, put $d_\nu=\max(\dpi{\alpha_J(\nu)},\dpi{\alpha_K(\nu)})$; then $d_{JK}\le d_\nu$, and Theorem~\ref{thm:stab} and $U^\ast$ give $\gb(d_{JK}/2)\le q-4\le2\gb(d_\nu)$. The method gives nothing in the $H$ direction: if only the $H$-edge at a vertex moves away from $\pi\Z$, then $d_{JK}=0$.

\subsection{Closed and balanced edges}\label{sec:five-skel}

At a point where every edge is closed or balanced, $\gb$ is $0$ on closed edges and $1$ on balanced ones, so by \eqref{eq:vertexcost} a vertex with $j$ closed edges has $\Sigma(v_\nu)=7-j$, and $U^\ast=7-\Delta$.

\begin{conjecture}[Closed and balanced edges]\label{conj:skel}
At the $64$ points where $x=\frac\pi2$ and every edge is closed or balanced, $q=U^\ast=7-\Delta$, where $\Delta$ is the maximal number of closed edges at a vertex.
\end{conjecture}
The restriction to $x=\frac\pi2$ is needed: with all edges balanced and $x=0$, Proposition~\ref{prop:xline} gives $q\le6<U^\ast=7$. For $\Delta=3$ and for the triangles of Theorem~\ref{thm:tri}, $q=U^\ast$ holds for every $x$, and numerically also for the four-cycle of balanced edges of Theorem~\ref{thm:cycle} (\S\ref{sec:numother}).

Up to the permutations of the vertices (\S\ref{sec:vertex}), a point is given by the graph of its closed edges on the four vertices, and there are $11$ such graphs (Table~\ref{tab:skel}).
The conjecture is proved for $\Delta=3$ (Theorem~\ref{thm:five4}), for $\Delta=2$, and for $\Delta=1$ when the closed edges form a matching (Theorem~\ref{thm:cycle}).
For $\Delta=2$, let the vertex $\nu$ have two closed edges and the balanced edge $\nu c$. If the edge opposite $\nu c$ is balanced, these two edges form a balanced matching and Theorem~\ref{thm:five5} gives $q=5$ (at $x=\frac\pi2$ every matching is unbiased with $F$, and $\nu$ has its two other edges closed).
If it is closed, the closed edges contain the triangle on the three vertices other than $c$; since $\Delta=2$, the two other edges at $c$ are balanced, and this is the configuration of Theorem~\ref{thm:tri}.
In all, $57$ of the $64$ points are proved. The remaining $7$ hold numerically (\S\ref{sec:numother} and \S\ref{sec:numxline}): the six points with exactly one closed edge, where $q=6$, and $\Delta=0$, which is $q(\theta_{\mathrm{MUB}})=7$.

\begin{table}[ht]\centering\small
\begin{tabular}{@{}lccl@{}}
\toprule
closed edges & points & $\Delta$ & $q=7-\Delta$\\
\midrule
none & $1$ & $0$ & numerical \cite{RMM17}\\
one edge & $6$ & $1$ & numerical\\
two opposite edges & $3$ & $1$ & Theorem~\ref{thm:cycle}\\
two adjacent edges; path of three edges; four-cycle & $12+12+3$ & $2$ & Theorem~\ref{thm:five5}\\
triangle & $4$ & $2$ & Theorem~\ref{thm:tri}\\
star; triangle with a pendant edge; five edges; all six & $4+12+6+1$ & $3$ & Theorem~\ref{thm:five4}\\
\bottomrule
\end{tabular}
\caption{The $64$ points of Conjecture~\ref{conj:skel}, grouped by the graph of closed edges up to permutations of the vertices.}\label{tab:skel}
\end{table}

\paragraph{Example: reading the table.} In the row ``triangle'' the edges $\mathrm{AB},\mathrm{BC},\mathrm{CA}$ are closed ($r,y,t\in\pi\Z$) and the star of $\mathrm D$ is balanced ($s,u,z\in\frac\pi2+\pi\Z$). The vertices $\mathrm A,\mathrm B,\mathrm C$ have two closed edges each and $\mathrm D$ has none, so $\Delta=2$ and $U^\ast=7-2=5$; indeed $\Sigma(v_{\mathrm A})=4+\gb(r)+\gb(t)+\gb(z)=4+0+0+1=5$ and $\Sigma(v_{\mathrm D})=7$. The value $5$ is the one proved in Theorem~\ref{thm:tri}.

\begin{theorem}[Lower bound $5$: one balanced matching]\label{thm:five5}
Let both edges of a matching $M_1$ be balanced, and suppose one of the other two matchings, $M_3$, is unbiased with $F$; let $M_2$ be the remaining one.
(If $M_1\in\{J,K\}$ one can take $M_3=H$; if $M_1=H$ this requires $\cos x\sin r=\cos x\sin s=0$ or $\cos x\sin t=\cos x\sin u=0$.)
Then $q(\theta)\ge5$, and $q(\theta)=5$ iff some vertex has its $M_2$- and $M_3$-edges closed. The minimisers are these vertices and, if all four $M_2$- and $M_3$-edges are closed and in addition $M_1=H$ or $x\in\frac\pi2+\pi\Z$, the midpoints $(v_X\pm v_Y)/\sqrt2$ of the edges $XY$ of $M_1$.
\end{theorem}
\begin{proof}
\emph{Bound.} Proposition~\ref{prop:open4} gives $h_I+h_{M_1}+h_{M_2}\ge3$ through the inequalities (a)--(e) of its proof, and (f) $h_F+h_{M_3}\ge2$ by Lemma~\ref{lem:MU}. Hence $\Sigma\ge5$.

\emph{Vertices.} By \eqref{eq:vertexcost}, $\Sigma(v_\nu)=5+\gb(\alpha_{M_2}(\nu))+\gb(\alpha_{M_3}(\nu))$.

\emph{Equality.} Let $\Sigma(\psi)=5$; then (a)--(f) are equalities: in the notation of the proof of Proposition~\ref{prop:open4}, (a), (b) are the Holevo steps, (c) the grouping of $M_2$ by $\sZ_Q$, and (d), (e) the Pauli bounds. We distinguish $\Ent=0$ and $\Ent>0$.

\emph{Product states} ($\Ent=0$, $\psi=\phi\otimes\chi$). By (e) and Lemma~\ref{lem:pauli}, $\phi$ is an eigenvector of $\sigma_x$ or $\sigma_z$. By equality in (c), in each occupied subspace $\{Q=\mathrm{const}\}$ the normalised projection $\phi\otimes\ket Q$ of $\psi$ is a column of $M_2$; such columns have Bloch vectors in the $yz$ plane (Lemma~\ref{lem:frame}(2)), so $\phi$ is not a $\sigma_x$ eigenvector, $\phi=\ket P$, and in every occupied subspace the $M_2$-edge is closed. By (d), $\chi$ is an eigenvector of $\sigma_x$, $\sigma_y$ or $\sigma_z$.
If $\chi=\ket Q$, $\psi$ is a vertex, and $\Sigma=5$ forces its $M_2$- and $M_3$-edges closed.
Otherwise both subspaces are occupied, so both $M_2$-edges are closed, and $\psi=(v_X+wv_Y)/\sqrt2$ on an edge $XY$ of $M_1$ with $w=\pm1$ or $w=\pm\iu$.
By Lemma~\ref{lem:mid}, $h_{M_3}\ge1$ with equality iff both $M_3$-edges are closed, and $h_F\ge\frac32$ for $w=\pm\iu$. So (f) holds only if $w=\pm1$, $h_F=1$ and both $M_3$-edges are closed; by Lemma~\ref{lem:mid}(3), $h_F=1$ at $w=\pm1$ iff $M_1=H$ or $x\in\frac\pi2+\pi\Z$. Then all four $M_2$- and $M_3$-edges are closed, and every vertex has closed $M_2$- and $M_3$-edges.

\emph{Entangled states} ($\Ent>0$). Then both rows $C_{0\cdot},C_{1\cdot}$ (the unnormalised conditional states of $Q$ given $\sZ_P$) are nonzero and not parallel. Equality in (b) and Lemma~\ref{lem:holevo} make them the two $\sigma_y$ eigenvectors.
The conditional states of $Q$ given $\sX_P$ are proportional to $C_{0\cdot}\pm C_{1\cdot}$, which are nonzero and not parallel; equality in (a) and Lemma~\ref{lem:holevo} make them the two $\sigma_x$ eigenvectors, and their orthogonality forces $|C_{0\cdot}|=|C_{1\cdot}|$.
Writing $C_{0\cdot}=\frac12(1,\epsilon_1\iu)$ and $C_{1\cdot}=\frac{e^{\iu\phi}}2(1,-\epsilon_1\iu)$ with $\epsilon_1=\pm1$, up to a global phase, the condition $C_{0\cdot}+C_{1\cdot}\propto(1,\pm1)$ gives $e^{\iu\phi}=\pm\iu$. So, up to a phase,
\[
 C=\frac12\begin{pmatrix}1&\epsilon_1\iu\\ \epsilon_2\iu&\epsilon_1\epsilon_2\end{pmatrix},\qquad \epsilon_1,\epsilon_2\in\{\pm1\},
\]
four states for each ordered pair $(M_1,M_2)$. All four vertex weights equal $\frac14$, so each edge of $M_3$ carries weight $\frac12$ and $h_{M_3}\ge1$.
For example, for $(M_1,M_2)=(H,J)$ the labels are $\mathrm A=(0,0)$, $\mathrm D=(0,1)$, $\mathrm B=(1,0)$, $\mathrm C=(1,1)$, and $\epsilon_1=\epsilon_2=1$ gives $\psi=\frac12(v_{\mathrm A}+\iu v_{\mathrm B}+v_{\mathrm C}+\iu v_{\mathrm D})$; by Table~\ref{tab:V}, $p^F=\bigl(\frac14,\frac14,\frac{1-\cos x}4,\frac{1+\cos x}4\bigr)$.
By the symmetry $J\leftrightarrow K$ the ordered pairs $(H,J)$, $(J,H)$ and $(J,K)$ suffice; the same computation gives this distribution, up to order, for the four states of $(H,J)$ and of $(J,H)$, and the uniform one for those of $(J,K)$.
In both cases $h_F\ge\frac32$, so $h_F+h_{M_3}\ge\frac52$ and (f) fails.
\end{proof}

Theorem~\ref{thm:five5} needs a matching with both edges balanced. The triangle configuration below has none; in the four-cycle of balanced edges it applies but gives only $q>5$, while the value is $6$. For both we compare the entropy of each edge basis with $h_V$ and apply Corollary~\ref{cor:berta}.
\paragraph{The real part $\sigma$ of a pure state.} Corollary~\ref{cor:berta} is an inequality for mixed states, and a pure state has $S=0$, so applied directly it gains nothing. The gain comes from the following observation, which we use before Theorems~\ref{thm:tri} and~\ref{thm:cycle}. Fix a real orthonormal basis $B=\{b_k\}$ of $\C^4$, write $\psi=\psi_1+\iu\psi_2$ with $\psi_1,\psi_2\in\R^4$ (coordinates with respect to a real orthonormal basis), and let $\bar\psi=\psi_1-\iu\psi_2$ be the complex conjugate. Because the $b_k$ are real,
\[
 |\braket{b_k}{\psi}|^2=\langle b_k,\psi_1\rangle^2+\langle b_k,\psi_2\rangle^2=|\braket{b_k}{\bar\psi}|^2 ,
\]
so a real basis cannot distinguish $\psi$ from $\bar\psi$. We may therefore replace $\ket\psi\!\bra\psi$ by the equal mixture of $\psi$ and $\bar\psi$,
\begin{equation}\label{eq:sigmadef}
 \sigma:=\mathrm{Re}\ket\psi\!\bra\psi=\tfrac12\bigl(\ket\psi\!\bra\psi+\ket{\bar\psi}\!\bra{\bar\psi}\bigr)=\psi_1\psi_1^{\mathsf T}+\psi_2\psi_2^{\mathsf T},
\end{equation}
without changing the outcome probabilities, hence the entropies, of any real basis: $p^B(\psi)=p^B(\sigma)$. Real bases among ours are $I$, $V$, and $F$ for $x\in\frac\pi2+\pi\Z$. The state $\sigma$ is mixed as soon as $\psi_1,\psi_2$ are linearly independent, and Corollary~\ref{cor:berta} then gives, for two real bases,
\begin{equation}\label{eq:bertasigma}
 h_{B_1}(\psi)+h_{B_2}(\psi)=h_{B_1}(\sigma)+h_{B_2}(\sigma)\ \ge\ -2\log c+S(\sigma),
\end{equation}
with the extra term $S(\sigma)$ that a pure state would not give. The entropy of $\sigma$ is explicit. The nonzero eigenvalues of $\sigma$ are those of the Gram matrix $\mathcal G$ of $(\psi_1,\psi_2)$, namely $\frac{1\pm\tau}2$ with $\tau=|\psi^{\mathsf T}\psi|$
(since $|\psi^{\mathsf T}\psi|^2=(|\psi_1|^2-|\psi_2|^2)^2+4(\psi_1\cdot\psi_2)^2=1-4\det\mathcal G$), so, if $c_X$ are the coordinates of $\psi$ in any real orthonormal basis,
\begin{equation}\label{eq:Rerho}
 S(\sigma)=\hb\Bigl(\frac{1-\tau}2\Bigr),\qquad \tau=\Bigl|\sum_X c_X^2\Bigr| .
\end{equation}
\paragraph{Example: $S(\sigma)>0$.} Let $\psi=(v_{\mathrm A}+\iu v_{\mathrm B})/\sqrt2$, a balanced midpoint of the edge $\mathrm{AB}$. Then $\psi_1=v_{\mathrm A}/\sqrt2$, $\psi_2=v_{\mathrm B}/\sqrt2$ and $\sigma=\frac12(\ket{v_{\mathrm A}}\!\bra{v_{\mathrm A}}+\ket{v_{\mathrm B}}\!\bra{v_{\mathrm B}})$, with $\tau=\bigl|(\frac1{\sqrt2})^2+(\frac\iu{\sqrt2})^2\bigr|=0$ and $S(\sigma)=\hb(\frac12)=1$ by \eqref{eq:Rerho}. The probabilities in $I$ and $V$ are the same for $\psi$ and $\sigma$ ($h_I=2$, $h_V=1$), but Corollary~\ref{cor:berta} now gives $h_I+h_V\ge2+1=3$ instead of $2$: one full bit is gained, and here it is attained.

We write $\psi=\sum_Xc_Xv_X$, $p_X=|c_X|^2$, $\eta(\mu)=-\mu\log\mu$, $h_V=\sum_X\eta(p_X)$, and $\sigma=\mathrm{Re}\ket\psi\!\bra\psi$ in the basis $V$.

We next prove Lemma~\ref{lem:Mgroup}, which writes the entropy of an edge basis through the vertex distribution $p^V$ when its edges are closed or balanced; it is the common first step of Theorems~\ref{thm:tri} and~\ref{thm:cycle}.

\begin{lemma}[Entropy of an edge basis]\label{lem:Mgroup}
Let $M$ be a matching each of whose edges is closed or balanced. For a balanced edge $e=\{a,b\}$ with $\mu_e=p_a+p_b>0$ put $\zeta_e=\hb(p_a/\mu_e)$, $k_e=2\,\mathrm{Im}(\bar c_ac_b)/\mu_e$ and $\beta_e=\hb(\frac{1+k_e}2)=1-\varphi(k_e)$. Then
$h_M=h_V-\sum_{e}\mu_e(\zeta_e-\beta_e)$, the sum over the balanced edges of $M$ with $\mu_e>0$.
\end{lemma}
\begin{proof}
A closed edge contributes its two vertices as columns, with weights $p_a,p_b$. A balanced edge contributes $(v_a\pm\iu v_b)/\sqrt2$, with weights $\mu_e\frac{1\pm k_e}2$. Group the outcomes by edges.
\end{proof}

\begin{theorem}[Triangles]\label{thm:tri}
If the three edges at a vertex $\nu$ are balanced and the three edges not containing $\nu$ are closed, then for every $x$ and every pure state $\psi$
\[
 \Sigma(\psi)-5\ \ge\ \tfrac3{20}\,|\braket{v_\nu}\psi|^2 .
\]
Hence $q(\theta)=5$ for every $x$, attained exactly at the three vertices other than $\nu$.
\end{theorem}
\begin{proof}
Choose the global phase so that $c_\nu\ge0$, and write $c_X=a_X+\iu b_X$ ($b_\nu=0$) and $p=p_\nu$. For each of the three vertices $X\ne\nu$ put $\mu_X=p+p_X$.

\emph{Step 1.} Each matching contains one edge $\nu X$ at $\nu$ (balanced) and the opposite edge (closed). By Lemma~\ref{lem:Mgroup} its entropy is $h_V-\mu_X(\zeta_X-\beta_X)$.

\emph{Step 2.} $I$ and $V$ are real and unbiased, so Corollary~\ref{cor:berta}, applied as in \eqref{eq:bertasigma} to $\sigma$ of \eqref{eq:sigmadef}, gives $h_I+h_V\ge2+S(\sigma)$. For every $x$, $F$ and $V$ are unbiased (Lemma~\ref{lem:edge}(3)), so $h_F+h_V\ge2$.

\emph{Step 3.} Adding, $\Sigma\ge4+S(\sigma)+h_V-\sum_X\mu_X(\zeta_X-\beta_X)$. Using $\mu_X\zeta_X=\eta(p)+\eta(p_X)-\eta(\mu_X)$, $\sum_X\mu_X=1+2p$ and $\beta_X=1-\varphi(k_X)$ by \eqref{eq:phi},
\[
 \Sigma-5\ \ge\ D+S(\sigma)-\sum_X\mu_X\varphi(k_X),\qquad D=2p+\sum_X\eta(\mu_X)-2\eta(p).
\]

\emph{Step 4.} If $p=0$ then $\Sigma-5\ge D=\sum_X\eta(p_X)\ge0$, with equality only if $\psi$ is a vertex. If $p=1$ then $\psi=v_\nu$ and $\Sigma=7$. Let $0<p<1$, so $\mu_X>0$.
(a) By Lemma~\ref{lem:series}(i), $\mu_X\varphi(k_X)\le\mu_Xk_X^2=4p\,b_X^2/\mu_X$, since $\mathrm{Im}(\bar c_\nu c_X)=\sqrt{p}\,b_X$.
(b) By \eqref{eq:Rerho} and Lemma~\ref{lem:series}(i), $S(\sigma)\ge4\det\mathcal G$; by Lagrange's identity $\det\mathcal G=\sum_{i<j}(a_ib_j-a_jb_i)^2\ge\sum_X(a_\nu b_X)^2=p\sum_Xb_X^2$.
(c) $b_X^2\le p_X$. Therefore
\[
 \Sigma-5\ \ge\ D-\sum_X4p\,b_X^2\,\frac{1-\mu_X}{\mu_X}\ \ge\ D-\sum_X4p\,p_X\,\frac{1-\mu_X}{\mu_X}.
\]

\emph{Step 5.} Let $\epsilon_X=\eta(\mu_X)-\eta(p)\frac{1-\mu_X}{1-p}\ge0$ (concavity of $\eta$ on $[p,1]$: chord through $(p,\eta(p))$ and $(1,0)$). Since $\sum_X(1-\mu_X)=2(1-p)$, $D=2p+\sum_X\epsilon_X$, and with $p_X=\mu_X-p$,
\[
 \Sigma-5\ \ge\ p\sum_X\Psi(p,\mu_X),\qquad \Psi(p,\mu)=\frac{\epsilon(p,\mu)}p+\frac23-4\Bigl(1-\frac p\mu\Bigr)(1-\mu),
\]
with $\epsilon(p,\mu)=\eta(\mu)-\eta(p)\frac{1-\mu}{1-p}$. Lemma~\ref{lem:Psi} (Appendix~\ref{app:lemmas}) gives $\Psi\ge\frac1{20}$, hence $\Sigma-5\ge\frac3{20}p$.

\emph{Attainment.} A vertex $Y\ne\nu$ has one balanced edge (towards $\nu$) and two closed edges, so $\Sigma(v_Y)=5$ by \eqref{eq:vertexcost}.
\end{proof}

Numerically the best constant in Theorem~\ref{thm:tri} is $2$, the largest possible since $\Sigma(v_\nu)=7$ (\S\ref{sec:numother}).

\begin{theorem}[Four-cycle]\label{thm:cycle}
If $x\in\frac\pi2+\pi\Z$, both edges of one matching are closed and the other four edges are balanced, then $q(\theta)=6$, attained at the four vertices and at the midpoints $(v_P\pm v_Q)/\sqrt2$ of the balanced edges.
\end{theorem}
\begin{proof}
The balanced edges form a $4$-cycle. Since $x\in\frac\pi2+\pi\Z$, $q$ is invariant under the permutations of the vertices (\S\ref{sec:vertex}), so we may relabel the vertices so that the cycle is $\mathrm A$-$\mathrm B$-$\mathrm C$-$\mathrm D$-$\mathrm A$ and the two balanced matchings are $\{\mathrm{AB},\mathrm{CD}\}$ and $\{\mathrm{BC},\mathrm{DA}\}$.
For a balanced edge $e=\{a,b\}$ with $\mu_e>0$ use the notation of Lemma~\ref{lem:Mgroup} and put $m_e=|c_a^2+c_b^2|/\mu_e$; edges with $\mu_e=0$ contribute nothing below.

\emph{Step 1.} The closed matching has entropy $h_V$, and each balanced matching $M$ has $h_M=h_V-\sum_{e\in M}\mu_e(\zeta_e-\beta_e)$ (Lemma~\ref{lem:Mgroup}).
For $x\in\frac\pi2+\pi\Z$ the matrix $F$ is real, and it is unbiased with $V$; so Corollary~\ref{cor:berta}, applied as in \eqref{eq:bertasigma}, gives $h_I+h_V\ge2+S(\sigma)$ and $h_F+h_V\ge2+S(\sigma)$. Adding the five entropies,
\[
 \Sigma\ \ge\ 4+2S(\sigma)+h_V-\sum_{e\ \mathrm{balanced}}\mu_e(\zeta_e-\beta_e).
\]

\emph{Step 2.} Each vertex lies on two balanced edges, so $\sum_e\mu_e=2$ and $\sum_e\mu_e\zeta_e=2h_V-\hb(p_{\mathrm A}+p_{\mathrm B})-\hb(p_{\mathrm B}+p_{\mathrm C})$ (use $\mu_e\zeta_e=\eta(p_a)+\eta(p_b)-\eta(\mu_e)$ and $\mu_{\mathrm{AB}}+\mu_{\mathrm{CD}}=\mu_{\mathrm{BC}}+\mu_{\mathrm{DA}}=1$). Hence
\[
 \Sigma-6\ \ge\ R+2S(\sigma)-\sum_{e\ \mathrm{balanced}}\mu_e\varphi(k_e),\qquad R=\hb(p_{\mathrm A}+p_{\mathrm B})+\hb(p_{\mathrm B}+p_{\mathrm C})-h_V .
\]
For the vertex measured in $V$ let $\chi_1$ indicate $\{\mathrm A,\mathrm B\}$ and $\chi_2$ indicate $\{\mathrm B,\mathrm C\}$. The pair $(\chi_1,\chi_2)$ determines the vertex, so $R=I(\chi_1;\chi_2)\ge0$.

\emph{Step 3.} For two complex numbers, $|c_a^2+c_b^2|^2+(2\,\mathrm{Im}\,\bar c_ac_b)^2=(|c_a|^2+|c_b|^2)^2$, so $k_e^2=1-m_e^2$. By Lemma~\ref{lem:series}(ii),
$\varphi(k_e)\le1-\varphi(m_e)=\Gamma(m_e)$, where $\Gamma(m)=\hb\bigl(\frac{1-m}2\bigr)$ is concave and decreasing on $[0,1]$. For a balanced matching $M$ the masses $\mu_e$, $e\in M$, sum to $1$, so
\[
 \sum_{e\in M}\mu_e\varphi(k_e)\le\sum_{e\in M}\mu_e\Gamma(m_e)\le\Gamma\Bigl(\sum_{e\in M}\mu_em_e\Bigr)\le\Gamma(\tau)=S(\sigma),
\]
because $\tau=|\sum_Xc_X^2|\le\sum_{e\in M}|c_a^2+c_b^2|=\sum_{e\in M}\mu_em_e$, and by \eqref{eq:Rerho}. Summing over the two balanced matchings, $\sum_e\mu_e\varphi(k_e)\le2S(\sigma)$, so $\Sigma\ge6$.

\emph{Attainment.} Each vertex has one closed and two balanced edges, so $\Sigma(v_\nu)=6$ by \eqref{eq:vertexcost}. A midpoint $(v_P\pm v_Q)/\sqrt2$ of a balanced edge has, by Lemma~\ref{lem:mid} and $\sin x=\pm1$, entropy $1$ in $I$, $F$, its own matching and the closed matching, and $2$ in the other balanced matching.
\end{proof}

Numerically $q=6$ in the configuration of Theorem~\ref{thm:cycle} also for other values of $x$, both when the closed matching is $H$ and when it is $J$ (\S\ref{sec:numother}); the proof uses $x\in\frac\pi2+\pi\Z$ only to apply Corollary~\ref{cor:berta} to the real basis $F$.

\subsection{\texorpdfstring{The $x$-line}{The x-line}}\label{sec:five-xline}

For $\Delta=0$ Conjecture~\ref{conj:skel} is the value $7$ at $\theta_{\mathrm{MUB}}$. Along the line through $\theta_{\mathrm{MUB}}$ on which only $x$ varies, an explicit family of states gives an upper bound, which numerically is exact (Conjecture~\ref{conj:xline}).

\begin{proposition}[The $x$-line]\label{prop:xline}
Let $\theta_x=(x,\frac\pi2,\dots,\frac\pi2)$ (all edges balanced). For $b\in\R$ the state $\psi_b=\frac12(v_{\mathrm A}+\iu E_bv_{\mathrm B}-\iu E_bv_{\mathrm C}+v_{\mathrm D})$ satisfies
$\Sigma(\psi_b)=6+\gb(x-b)+2\gb(b)$. Hence, with $\gb$ as in \eqref{eq:gdef}, $q(\theta_x)\le\bar q(x):=6+\min_b[\gb(x-b)+2\gb(b)]$; in particular $q\le6$ at $\theta_x$ with $x=0$.
\end{proposition}
\begin{proof}
From Table~\ref{tab:V}: $p^I$ and $p^H$ are uniform; $p^F=(0,0,\sin^2\frac{x-b}2,\cos^2\frac{x-b}2)$; $p^J$ and $p^K$ are, up to order, $\frac12(\cos^2\frac b2,\sin^2\frac b2,\sin^2\frac b2,\cos^2\frac b2)$.
So $h_I=h_H=2$, $h_F=\gb(x-b)$ and $h_J=h_K=1+\gb(b)$.
\end{proof}
At $x=\frac\pi2$ the family gives no state below the vertices: since $\gb(\alpha)=1-\varphi(\cos\alpha)$ by \eqref{eq:gphi}, Lemma~\ref{lem:series}(ii) gives $\gb(\frac\pi2-b)+2\gb(b)=3-\varphi(\sin b)-2\varphi(\cos b)\ge1$, so $\bar q(\frac\pi2)=7$. Along the line, $\bar q$ goes from $6$ at $x=0$ to $7$ at $\theta_{\mathrm{MUB}}$.

\begin{conjecture}[Equality on the $x$-line]\label{conj:xline}
$q(\theta_x)=\bar q(x)$ for every $x$ (numerically, to within $1.3\cdot10^{-14}$ at $22$ computed values of $x$; see \S\ref{sec:numxline} and Figure~\ref{fig:xline}).
\end{conjecture}

\section{Numerical results}\label{sec:numerics}

This section collects all the numerical results of the paper: the $x$-line of five bases (\S\ref{sec:numxline}), the quadruple $IFJK$ on its critical line (\S\ref{sec:numifjk}), a multi-parameter scan for $IFJK$ (\S\ref{sec:numscan}) and the further numerical observations quoted next to the theorems of Sections~\ref{sec:three}--\ref{sec:five} (\S\ref{sec:numother}). The first three are the numerical support for Conjectures~\ref{conj:xline} and~\ref{conj:IFJK}. Every number is the value of $\Sigma_T$ at an actual state, hence an upper bound on $q_T(\theta)$, and is used as evidence, never as a proof. The minimisation procedure, the seeds and the origin of the data are described in \S\ref{sec:nummethods}.

\subsection{\texorpdfstring{Five bases on the $x$-line}{Five bases on the x-line}}\label{sec:numxline}

\begin{figure}[ht]\centering
\includegraphics[width=0.78\textwidth]{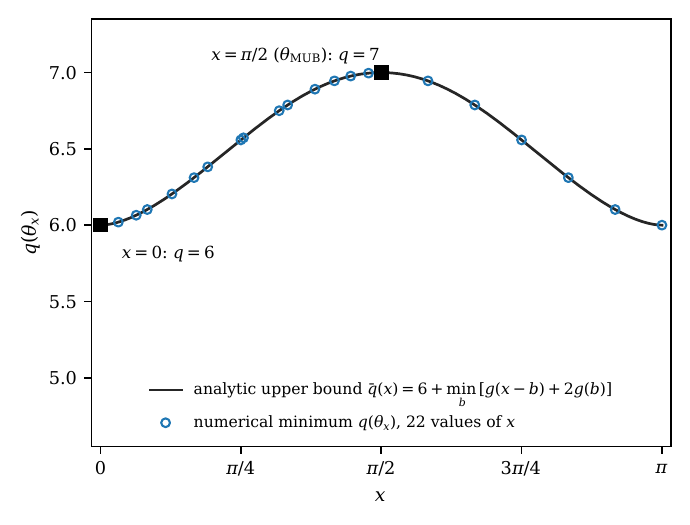}
\caption{The five bases on the $x$-line $\theta_x=(x,\frac\pi2,\dots,\frac\pi2)$ (Conjecture~\ref{conj:xline}). Black curve: the analytic upper bound $\bar q(x)=6+\min_b[\gb(x-b)+2\gb(b)]$ of Proposition~\ref{prop:xline}. Circles: numerical minimum $q(\theta_x)$ at $22$ values of $x$ ($13$ equally spaced with step $\frac\pi{12}$, and $9$ further values in $(0,\frac\pi2)$; the values $x=0$ and $x=\frac\pi2$ belong to both series and were computed twice, with results agreeing to $10^{-14}$). The squares mark $x=0$, where $q=6$, and $x=\frac\pi2$, the MUB point $\theta_{\mathrm{MUB}}$, where $q=7$. The numerical minima lie on the curve to within $1.3\cdot10^{-14}$; the curve is symmetric under $x\mapsto\pi-x$.}\label{fig:xline}
\end{figure}

Let $\theta_x=(x,\frac\pi2,\dots,\frac\pi2)$ be the $x$-line of Proposition~\ref{prop:xline}, on which all six edges are balanced and only $F_4(x)$ changes. Figure~\ref{fig:xline} compares the numerical minimum $q(\theta_x)$ for the five bases with the analytic upper bound $\bar q(x)=6+\min_b[\gb(x-b)+2\gb(b)]$. Each point is a minimum computed with two independent seeds, and the two minima agree to within $10^{-14}$ at the $13$ equally spaced values of $x$; the origin of the data is described in \S\ref{sec:numdata}.

The minimum varies continuously from $6$ at $x=0$ to the MUB value $7$ at $x=\frac\pi2$, and follows $\bar q(x)$ at all $22$ computed values of $x$; the largest deviation is $|q(\theta_x)-\bar q(x)|=1.3\cdot10^{-14}$, at the level of the rounding error. The value $q=7$ at $x=\frac\pi2$ is the numerical value of \cite{RMM17}, and $q(\theta_x)<7$ at every computed $x\ne\frac\pi2$, which is the reason why Conjecture~\ref{conj:skel} is stated at $x=\frac\pi2$ only. This supports Conjecture~\ref{conj:xline}; the upper bound $q\le\bar q$ is proved, the lower bound is not.

\subsection{\texorpdfstring{The quadruple $IFJK$ on the critical line}{The quadruple IFJK on the critical line}}\label{sec:numifjk}

\begin{figure}[ht]\centering
\includegraphics[width=0.78\textwidth]{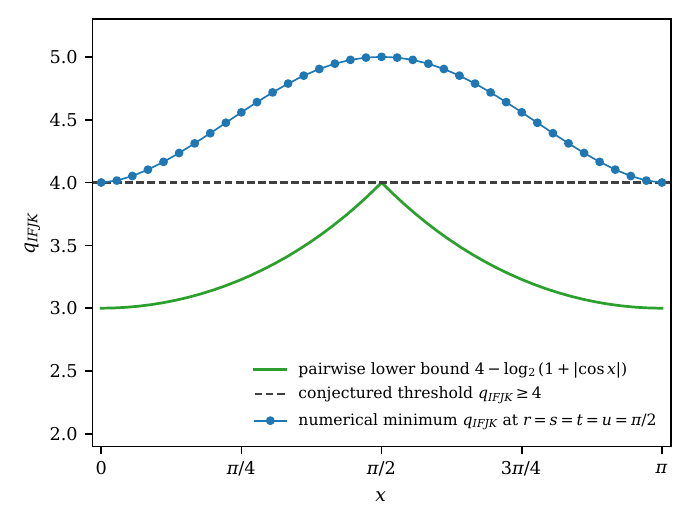}
\caption{The quadruple $IFJK$ at $r=s=t=u=\frac\pi2$ (all four edges balanced; $y,z$ do not enter), as a function of $x$ (Conjecture~\ref{conj:IFJK}). Blue: numerical minimum $q_{IFJK}(x)$ at $37$ equally spaced values of $x\in[0,\pi]$, two seeds each. Green: the lower bound $4-\log_2(1+|\cos x|)$ of Proposition~\ref{prop:IFJK}, which falls to $3$ at $x\in\pi\Z$. Dashed: the value $4$ of Conjecture~\ref{conj:IFJK}. The numerical minimum equals $4$ at $x=0,\pi$ (to within $3\cdot10^{-15}$) and $5$ at $x=\frac\pi2$.}\label{fig:ifjk}
\end{figure}

The pairwise argument of Proposition~\ref{prop:IFJK} gives $q_{IFJK}\ge4-\log(1+|\cos x|)$ when $r,s,t,u\in\frac\pi2+\pi\Z$ (all four edges balanced, $\kappa_J=\kappa_K=|\cos x|$), which falls to $3$ at $x=0$. We compare it with the numerical minimum on this critical line in Figure~\ref{fig:ifjk}.

The numerical minimum never goes below $4$: it equals $4$ at $x=0$ and $x=\pi$, where the pairwise bound is $3$, and rises to $5$, the value at $\theta_{\mathrm{MUB}}$, at $x=\frac\pi2$. Hence the gap of $1$ between the pairwise bound and the numerical minimum is real at $x=0$ and it is the gap that Conjecture~\ref{conj:IFJK} asks to close. At all $37$ points the two seeds agree to within $10^{-14}$ (\S\ref{sec:numdata}). On the whole line the minimum coincides, to within $5.3\cdot10^{-15}$, with $\bar q(x)-2$, the value of the explicit state $\psi_b$ of Proposition~\ref{prop:xline} (for which $\Sigma_{IFJK}(\psi_b)=4+\gb(x-b)+2\gb(b)$).

\subsection{\texorpdfstring{A multi-parameter scan for $IFJK$}{A multi-parameter scan for IFJK}}\label{sec:numscan}

To test Conjecture~\ref{conj:IFJK} away from the critical line we ran a multi-parameter scan, with the protocols of \S\ref{sec:numdata}; all numbers are upper bounds on $q_{IFJK}$:
\begin{itemize}
\item the $32$ classes of parameters with $x,r,s,t,u\in\{0,\frac\pi2\}$: minimum $4$ (to within $10^{-13}$), maximum $5$; for two of the classes the two seeds disagree (by up to $5.3\cdot10^{-3}$), so the values found there are only upper bounds;
\item $30$ uniformly random $\theta\in[0,\pi]^7$: values between $4.0559$ and $4.7929$, all above the pairwise bound of Proposition~\ref{prop:IFJK} at the same point by at least $0.13$;
\item a joint minimisation of $\Sigma_{IFJK}$ over $(\theta,\psi)$, that is of $\min_\theta q_{IFJK}(\theta)$, from $1500$ random starts: smallest value $4$ (to within $10^{-13}$); no start went below $4-10^{-7}$, and $1314$ of the $1500$ ended within $10^{-6}$ of $4$, the others in local minima above $4$.
\end{itemize}
None of these runs contradicts $q_{IFJK}\ge4$, which remains a conjecture.

\subsection{Further numerical observations}\label{sec:numother}

This subsection collects the numerical values quoted next to the theorems of Sections~\ref{sec:three}--\ref{sec:five}. As above, each is the value at an actual state and hence an upper bound; \S\ref{sec:numdata} says which values come from the scan data and which from targeted runs.

\paragraph{Values at $\theta_{\mathrm{MUB}}$.} All ten triples give $q_T=3$ and all five quadruples give $q_T=5$, each to within $5.3\cdot10^{-15}$; for the five bases $q=7$ (\S\ref{sec:numxline}). These are the values of \cite{RMM17}; for the triples the value $3$ is also given by Theorem~\ref{thm:IFH}.

\paragraph{Check against a proved value.} For $q_{IFH}=3$ (Theorem~\ref{thm:IFH}) the numerical minimum equals $3$ to within $5\cdot10^{-15}$ on the $8$ classes with $x,y,z\in\{0,\frac\pi2\}$ and on the $30$ random values of $\theta$ of \S\ref{sec:numscan}.

\paragraph{The triples $IFJ$ and $IFK$ (Section~\ref{sec:three}).} At $(x,r,s)=(\frac\pi4,\frac\pi2,\frac\pi2)$ we find $q_{IFJ}=3.2389$ (the two seeds agree to within $10^{-15}$), where the lower bound $3-\frac12\log(1+\kappa_J)$ of Section~\ref{sec:three} is $2.614$. On the $30$ random values of $\theta$ the smallest minimum is $3.0044$ for both $IFJ$ and $IFK$ (all $30$ values reliable), and on the $8$ classes with angles in $\{0,\frac\pi2\}$ the values lie between $3$ and $3.4624$. So $q_{IFJ},q_{IFK}\ge3$ in all computed cases, while the proved lower bound is only $\frac52$.

\paragraph{The quadruples $IFHJ$ and $IFHK$ (Proposition~\ref{thm:IFHM}).} Among the $32$ classes with $x,y,z,r,s\in\{0,\frac\pi2\}$ (for $IFHJ$; $t,u$ in place of $r,s$ for $IFHK$), $21$ satisfy one of the conditions (i)--(iii) of Proposition~\ref{thm:IFHM}, and there the numerical value is $4$ to within $10^{-14}$, as proved. For the other $11$ classes the smallest value is $4.4882$ (for $10$ of them the two seeds agree). On the $30$ random values of $\theta$ the smallest minima are $4.0602$ for $IFHJ$ and $4.0108$ for $IFHK$. So $q_{IFHJ},q_{IFHK}>4$ in all computed cases outside (i)--(iii).

\paragraph{The points with one closed edge (Conjecture~\ref{conj:skel}).} At the six points with $x=\frac\pi2$, one closed edge and five balanced edges, $q=6$ to within $1.1\cdot10^{-14}$ (the two seeds agree to within $10^{-15}$). Together with $q(\theta_{\mathrm{MUB}})=7$ (\S\ref{sec:numxline}) these are the $7$ cases of Conjecture~\ref{conj:skel} not proved here.

\paragraph{The constant in Theorem~\ref{thm:tri}.} For the triangle configuration and $x=0,\,0.8,\,\frac\pi2,\,2.3$, the minimum over $\psi$ of $(\Sigma(\psi)-5)/|\braket{v_\nu}{\psi}|^2$ is $2$ to within $2\cdot10^{-14}$, whereas Theorem~\ref{thm:tri} proves the constant $\frac3{20}$; the value $2$ is attained at $\psi=v_\nu$, where $\Sigma(v_\nu)=7$. Among $2\cdot10^4$ random states for each value of $x$ the smallest ratio (over the four values of $x$) is $2.15$.

\paragraph{Theorem~\ref{thm:cycle} for other values of $x$.} For the four-cycle of balanced edges with the closed matching $H$ or $J$, $q=6$ to within $1.2\cdot10^{-14}$ at $x=0,\,0.37,\,1.1$ and $\frac\pi2$ (the two seeds agree to within $3\cdot10^{-15}$). The closed matching $K$ is equivalent to $J$ for every $x$, by the symmetry $J\leftrightarrow K$ of \S\ref{sec:background}.

\FloatBarrier
\section{Numerical methods}\label{sec:nummethods}

This section describes how the numbers of \S\ref{sec:numerics} were obtained: the minimisation procedure (\S\ref{sec:numproc}), and the seeds, the checks and the origin of each series of data (\S\ref{sec:numdata}).

\subsection{Minimisation procedure}\label{sec:numproc}

For a given $\theta$ and a set $T$ of bases, $q_T(\theta)$ is estimated as follows.
\begin{enumerate}
\item \emph{Candidates.} We evaluate $\Sigma_T$ on $2\cdot10^4$ Haar-random pure states of $\C^4$ (normalised complex Gaussian vectors), on the columns of all bases in $T$, and on the normalised superpositions $a+e^{\iu k\pi/4}b$, $k=0,\dots,7$, of any two such columns $a,b$. The columns and their superpositions include the vertices and the edge midpoints of \S\ref{sec:vertex}.
\item \emph{Refinement.} The $25$ candidates with the smallest $\Sigma_T$ are refined with the Nelder--Mead method in the six real parameters of a pure state (three hyperspherical angles and three phases), in two successive passes: the first with tolerance $10^{-9}$ in the parameters and $10^{-12}$ in the value, the second, starting from the result of the first, with $10^{-10}$ and $10^{-13}$; each pass stops after at most $4000$ iterations.
\item \emph{Output.} The smallest refined value is the numerical minimum, and all random draws use fixed seeds.
\end{enumerate}
The result is the value of $\Sigma_T$ at an actual state, hence an \emph{upper bound} on $q_T(\theta)$: a local search does not certify a global minimum. We use it as evidence, never as a proof. As a check of the procedure, the numerical minimum is compared with the exact upper bounds $\bar q(x)$ of Proposition~\ref{prop:xline} (\S\ref{sec:numxline}) and with the values proved in the cases where the exact value is known, such as $q_{IFH}=3$ (Theorem~\ref{thm:IFH}; \S\ref{sec:numother}). The polynomial computation in Lemma~\ref{lem:Psi} is not numerical in this sense: it uses exact rational arithmetic.

\subsection{Seeds, consistency checks and origin of the data}\label{sec:numdata}

\paragraph{Seeds and consistency check.} As a consistency check, every point is computed with two independent seeds, and the difference between the two minima is recorded; \S\ref{sec:numerics} reports it where it matters.

\paragraph{The $x$-line (Figure~\ref{fig:xline}).} The data are those of the earlier numerical work on this problem, obtained with the same minimiser, and were not recomputed for this paper. They form two series: $13$ equally spaced values of $x\in[0,\pi]$, with step $\frac\pi{12}$ and two seeds per point (the numbers of random and refined candidates are not recorded in the data file and may differ from those above), and $11$ values of $x\in[0,\frac\pi2]$, computed with two seeds, $6000$ random states and $20$ refined candidates. The two series share $x=0$ and $x=\frac\pi2$, so that there are $22$ distinct values of $x$.

\paragraph{The critical line of $IFJK$ (Figure~\ref{fig:ifjk}).} Computed for this paper with the procedure above, at $37$ equally spaced values of $x\in[0,\pi]$, with the seeds $101$ and $102$.

\paragraph{The scan for $IFJK$.} The $32$ classes of parameters and the $30$ random values of $\theta$ come from an earlier computation with the same minimiser, with seeds $11$ and $12$, $6000$ random states and $12$ refined candidates; a value is called reliable if the two seeds agree to within $10^{-4}$. The $30$ values of $\theta$ were drawn uniformly in $[0,\pi]^7$ with a fixed seed. The joint minimisation was computed for this paper: from each of $1500$ random starts, with $x,r,s,t,u$ uniform in $[0,\pi]$ (the angles $y,z$ do not enter $\Sigma_{IFJK}$) and a random pure state (random hyperspherical angles and phases), $\Sigma_{IFJK}$ is minimised over the five angles and the six real parameters of the state with the Nelder--Mead method, in two passes with the tolerances above and at most $6000$ iterations each, with the fixed seed $20261124$.

\paragraph{Further observations (\S\ref{sec:numother}).} Most of these values come from the scan data just described (the same seeds $11$ and $12$, $6000$ random states and $12$ refined candidates): the values at $\theta_{\mathrm{MUB}}$ for the triples and quadruples, the check of $q_{IFH}=3$, and the minima of $q_{IFJ}$, $q_{IFK}$, $q_{IFHJ}$ and $q_{IFHK}$ on the $30$ random values of $\theta$ and on the classes with angles in $\{0,\frac\pi2\}$; the sorting of the $32$ classes of $IFHJ$ and $IFHK$ according to the conditions (i)--(iii) of Proposition~\ref{thm:IFHM} was done on these data. The other values are \emph{targeted verification runs} of single configurations, not scans, computed for this paper with the procedure of \S\ref{sec:numproc} (default numbers of random and refined candidates) and the seeds $301$ and $302$: $q_{IFJ}$ at $(x,r,s)=(\frac\pi4,\frac\pi2,\frac\pi2)$, the six points with one closed edge, and the four-cycle for $x=0,0.37,1.1,\frac\pi2$ with closed matching $H$ or $J$. The constant of Theorem~\ref{thm:tri} was estimated by minimising $(\Sigma(\psi)-5)/|\braket{v_\nu}{\psi}|^2$ over $\psi$ with the Nelder--Mead method (tolerances and iteration limit as in \S\ref{sec:numproc}) from $40$ random starts (random hyperspherical angles and phases, seed $303$), and on $2\cdot10^4$ random states (seed $304$), at $x=0,0.8,\frac\pi2,2.3$. These are fixed values of $x$; no search over $x$ was made.

\paragraph{Scripts and data.} All scripts and raw numerical data used to produce the figures and the numbers of \S\ref{sec:numerics} are available from the author upon reasonable request, together with the verification scripts for \S\ref{sec:numother}.

\FloatBarrier
\section{Summary and open problems}\label{sec:progression}

Table~\ref{tab:summary} summarises the proved bounds and the known values at $\theta_{\mathrm{MUB}}$ for every subset $T$ of the bases.

\begin{table}[ht]\centering\small
\begin{tabular}{@{}lccp{0.40\textwidth}@{}}
\toprule
$T$ & $\min_\theta q_T$ & $q_T(\theta_{\mathrm{MUB}})$ & proved\\
\midrule
$IFH$ & $3$ & $3$ & $q\equiv3$ (lower bound \cite{Aza04,WYM09}); minimisers classified (Thm.~\ref{thm:IFH})\\
$IHJ,IHK,IJK,$ & $2$ & $3$ & $q\ge2$; equality iff (i) or (ii) of Thm.~\ref{thm:edge3}\\ $FHJ,FHK,FJK$&&&\\
$HJK$ & $0$ & $3$ & $q=0$ iff a closed star (Prop.~\ref{cor:HJK})\\
$IFJ,IFK$ & $\in[\frac52,3]$ & $3$ & $\ge3-\frac12\log(1+\kappa_J)$; numerically $\ge3$\\
\midrule
$IFHJ,IFHK$ & $4$ & $5$ & $q\ge4$; sufficient conditions for equality (Prop.~\ref{thm:IFHM})\\
$IHJK,FHJK$ & $2$ & $5$ & $q\ge2$; equality iff a closed star (Cor.~\ref{cor:HJK4}); $q_{IHJK}\ge3$ if both edges of a matching are balanced (Prop.~\ref{prop:open4})\\
$IFJK$ & $\in[3,4]$ & $5$ & $\ge4-\log(1+\min(\kappa_J,\kappa_K))\ge3$; $=4$ on explicit sets (Prop.~\ref{prop:IFJK}); $\ge4$ conjectured\\
\midrule
$IFHJK$ & $4$ & $7$ & $q\ge4$, $=4$ exactly on four tori; $5$ on families, $6$ at isolated points (\S\ref{sec:five})\\
\bottomrule
\end{tabular}
\caption{Results by subset $T$ (for $IFJ$, $IFK$ the bounds are stated with $\kappa_J$; replace it by $\kappa_K$ for $IFK$). The values at $\theta_{\mathrm{MUB}}$ for four and five bases are numerical \cite{RMM17} (our values: \S\ref{sec:numother} and \S\ref{sec:numxline}).}\label{tab:summary}
\end{table}

In all cases where the minimisers are determined here (Theorems~\ref{thm:IFH}, \ref{thm:edge3}, \ref{thm:five4}, \ref{thm:five5}, \ref{thm:tri}, Proposition~\ref{cor:HJK}, Corollary~\ref{cor:HJK4}), they are vertices or edge midpoints $(v_P\pm v_Q)/\sqrt2$, except in case (ii) of Theorem~\ref{thm:edge3}.
Away from these cases the minimisers are not known in closed form.

The following problems are open.
\begin{itemize}
\item $q_{IFJ},q_{IFK}\ge3$ (numerically, \S\ref{sec:numother}) and $q_{IFJK}\ge4$ (Conjecture~\ref{conj:IFJK});
\item whether conditions (i)--(iii) of Proposition~\ref{thm:IFHM} are also necessary; a possible route is the classification of the equality states of Lemma~\ref{lem:MU} for pairs of Hadamard matrices of order $4$;
\item stability in the $H$ direction (\S\ref{sec:five-four}); the optimal constant in Theorem~\ref{thm:tri}; Theorem~\ref{thm:cycle} for all $x$, and the complete set of its minimisers;
\item equality on the $x$-line (Conjecture~\ref{conj:xline}) and Conjecture~\ref{conj:skel}, including an analytic proof of $q(\theta_{\mathrm{MUB}})=7$.
\end{itemize}

\FloatBarrier
\appendix
\section{Two technical lemmas}\label{app:lemmas}

We prove here Lemma~\ref{lem:FJK4}, the last case of Theorem~\ref{thm:edge3} for $FJK$ (full support on the vertices); it is deferred to the appendix because it is a long computation.

\begin{lemma}[$FJK$ with full support on the vertices]\label{lem:FJK4}
Let $\psi=\sum_Xc_Xv_X$ with all $c_X\neq0$, such that on each of $\mathrm{AB},\mathrm{CD}$ (resp.\ $\mathrm{AC},\mathrm{BD}$) the normalised projection of $\psi$ is a column of $J$ (resp.\ $K$), and $p_{\mathrm A}p_{\mathrm D}=p_{\mathrm B}p_{\mathrm C}$ (conditions (a)--(c) in the proof of Theorem~\ref{thm:edge3}). Then $h_F+h_V\ge2$, with equality iff $x\in\pi\Z$, $r,s,t,u\in\frac\pi2+\pi\Z$ and $\psi\in\{f_2,f_3\}$ up to a phase.
\end{lemma}
\begin{proof}
By hypothesis the projections on $\mathrm{AB},\mathrm{CD},\mathrm{AC},\mathrm{BD}$ are columns that are not vertices, so $c_{\mathrm B}/c_{\mathrm A}$, $c_{\mathrm D}/c_{\mathrm C}$, $c_{\mathrm C}/c_{\mathrm A}$ are imaginary. Up to a phase
$(c_{\mathrm A},c_{\mathrm B},c_{\mathrm C},c_{\mathrm D})=(a,\iu b,\iu c,d)$ with $a>0$ and $b,c,d$ real and nonzero, and by (c) $a^2=\lambda\mu$, $b^2=\lambda(1-\mu)$, $c^2=(1-\lambda)\mu$, $d^2=(1-\lambda)(1-\mu)$ with $\lambda=p_{\mathrm A}+p_{\mathrm B}$, $\mu=p_{\mathrm A}+p_{\mathrm C}$ in $(0,1)$; hence $ad=\pm bc$.
Put $\xi_1=2\lambda-1$, $\xi_2=2\mu-1$, $\omega_1=2\,\mathrm{sgn}(c)\sqrt{\lambda(1-\lambda)}$, $\omega_2=2\,\mathrm{sgn}(b)\sqrt{\mu(1-\mu)}$, so $\xi_i^2+\omega_i^2=1$, $\omega_1\omega_2=4bc$ and, by Lemma~\ref{lem:series}(i), $h_V=\hb(\lambda)+\hb(\mu)\ge\ell:=\omega_1^2+\omega_2^2$,
with equality iff $\xi_1=\xi_2=0$. Table~\ref{tab:V} gives $p^F=(\Pi,\Pi,\Pi_+,\Pi_-)$ with
$\Pi=\frac{(a-d)^2+(b+c)^2}4$ and $\Pi_\pm=\frac{(a+d)^2+(b-c)^2\mp2(a+d)(b-c)\cos x}4$. Since $a^2+b^2+c^2+d^2=1$, $2\Pi=\frac12+bc-ad$. With $A_1=2\Pi$, $A_2=1-A_1$ and $k=(a+d)(b-c)\cos x/A_2$, grouping gives
$h_F=\hb(A_1)+A_1+A_2\,\hb\bigl(\frac{1-k}2\bigr)$.

\emph{Case $ad=bc$.} Then $A_1=\frac12$ and, substituting $d=bc/a$, $(a+d)(b-c)=\frac12(\xi_1\omega_2-\xi_2\omega_1)$, so $|k|\le|\omega_1|+|\omega_2|$ and $k^2\le2\ell$. Lemma~\ref{lem:series}(i) gives $h_F\ge2-\frac{k^2}2\ge2-\ell$, hence $h_F+h_V\ge2$;
equality would need $\xi_1=\xi_2=0$, i.e.\ $h_V=2$, but then $h_F+h_V\ge\frac72$.

\emph{Case $ad=-bc$.} Then $A_1=\frac{1+m}2$ with $m=\omega_1\omega_2$, and, substituting $d=-bc/a$, $(a+d)(b-c)=\frac12(\omega_2-\omega_1)$. If $m=1$ then $h_F\ge A_1=1$ and $h_V=2$, so $h_F+h_V\ge3$. Otherwise $k=\frac{(\omega_2-\omega_1)\cos x}{1-m}$, so $k^2\le\frac{(\omega_2-\omega_1)^2}{(1-m)^2}=\frac{\ell-2m}{(1-m)^2}$.
Lemma~\ref{lem:series}(i) gives $\hb(A_1)\ge4A_1A_2=1-m^2$ and $\hb(\frac{1-k}2)\ge1-k^2$, so $h_F\ge2-m^2-\frac{1-m}2k^2$. With $h_V\ge\ell$,
\[
 h_F+h_V-2\ \ge\ \ell-m^2-\frac{\ell-2m}{2(1-m)}=\frac{N}{2(1-m)},\qquad N=\ell(1-2m)+2m-2m^2+2m^3 .
\]
Since $\ell=\omega_1^2+\omega_2^2\ge2|\omega_1\omega_2|$, the domain is $|m|\le1$, $2|m|\le\ell\le2$; $N$ is affine in $\ell$, so its minimum is at $\ell=2|m|$ for $m\le\frac12$ and at $\ell=2$ for $m>\frac12$: for $0\le m\le\frac12$, $N\ge2m(1-m)(2-m)$ (at $\ell=2m$); for $m<0$, $N\ge2m^2(1+m)$ (at $\ell=-2m$); for $m>\frac12$, $N\ge2(1-m)(1-m^2)$ (at $\ell=2$). Hence $N\ge0$ and $h_F+h_V\ge2$.
Equality forces $\xi_1=\xi_2=0$, so $|\omega_1|=|\omega_2|=1$ and $m=-1$, since $m=1$ was treated above. Then $A_1=0$, $|k|=|\cos x|$, $h_V=2$ and $h_F=\hb\bigl(\frac{1\mp\cos x}2\bigr)$, which vanishes iff $x\in\pi\Z$;
$p^F$ is then concentrated on outcome $2$ or $3$, so $\psi\in\{f_2,f_3\}$. Conditions (a), (b) require $(v_P\pm\iu v_Q)/\sqrt2$ to be a column on each of the four edges, i.e.\ $|\tan\frac\alpha2|=1$ for $\alpha=r,s,t,u$, i.e.\ $r,s,t,u\in\frac\pi2+\pi\Z$.
\end{proof}

Lemma~\ref{lem:Psi} is the analytic estimate that closes Step~5 of the proof of Theorem~\ref{thm:tri}; it is proved here to keep that proof short.

\begin{lemma}[The function $\Psi$]\label{lem:Psi}
For $0<p\le\mu\le1$, $p<1$, the function $\Psi$ of the proof of Theorem~\ref{thm:tri} satisfies $\Psi(p,\mu)\ge\frac1{20}$.
\end{lemma}
\begin{proof}
Let $\lambda=\ln2$, $\xi=\mu/p\ge1$, $\mathcal A(\xi)=\xi-1-\ln\xi\ge0$, $\mathcal B(\mu)=\ln\frac1\mu-1+\mu\ge0$. Expanding $\eta$ gives
\[
 \frac{\epsilon(p,\mu)}p=\frac{(1-\mu)\mathcal A(\xi)+(\xi-1)\mathcal B(\mu)}{(1-p)\lambda},
\]
whose numerator is nonnegative; since $\frac1{1-p}\ge1$, $\Psi\ge\Psi_0(\xi,\mu):=\frac{(1-\mu)\mathcal A(\xi)+(\xi-1)\mathcal B(\mu)}\lambda+\frac23-4\bigl(1-\frac1\xi\bigr)(1-\mu)$, where $\xi\ge1$ and $\mu\in(0,1]$ are now independent.
At fixed $\xi$, $\partial_\mu\Psi_0=\frac{\xi-1}\lambda\bigl(\gamma(\xi)+1-\frac1\mu\bigr)$ with $\gamma(\xi)=\frac{4\lambda}\xi-1+\frac{\ln\xi}{\xi-1}$, and $\partial_\mu^2\Psi_0=\frac{\xi-1}{\mu^2\lambda}\ge0$.
If $\gamma(\xi)<0$, $\Psi_0$ decreases in $\mu$ and its minimum is $\Psi_0(\xi,1)=\frac23$. If $\gamma(\xi)\ge0$, the minimum is at $\mu^\ast=\frac1{1+\gamma}\in(0,1]$ and equals
$\frac23-\frac{(\xi-1)(\gamma-\ln(1+\gamma))}\lambda$.
For $\gamma\ge0$, $\ln(1+\gamma)\ge\frac{2\gamma}{2+\gamma}$ gives $\gamma-\ln(1+\gamma)\le\frac{\gamma^2}{2+\gamma}$, which increases in $\gamma$; and $\ln\xi\le\frac{\xi-1}{\sqrt\xi}$ gives $\gamma\le\bar\gamma:=\frac{4\lambda}\xi-1+\frac1{\sqrt\xi}$.
With $\zeta=\sqrt\xi$ and $\mathcal N=4\lambda+\zeta-\zeta^2$ one has $\bar\gamma=\mathcal N/\zeta^2$; $\gamma\ge0$ implies $\mathcal N\ge0$, i.e.\ $1\le\zeta\le\zeta_0:=\frac{1+\sqrt{1+16\lambda}}2<\frac94$. The claim then follows from
\[
 \Bigl(\frac23-\frac1{20}\Bigr)\lambda\,\zeta^2(2\zeta^2+\mathcal N)-(\zeta^2-1)\mathcal N^2\ \ge\ 0\qquad(1\le\zeta\le\zeta_0).
\]
On this interval $\mathcal N\ge0$, so $\lambda\zeta^2(2\zeta^2+\mathcal N)$ and $(\zeta^2-1)\mathcal N^2$ both increase with $\lambda$; replacing $\lambda$ by $0.69314718$ in the first term and by $0.69314719$ in the second gives a polynomial of degree $6$ with rational coefficients that bounds the left side from below.
It is positive at $\zeta=1$ and has no root in $[1,\frac94]$, by a Sturm sequence computed in exact rational arithmetic.
\end{proof}

\section*{Acknowledgments}
I thank Prof.\ Giovanni Chesi for his supervision and valuable discussions.

{\raggedright

}

\end{document}